\newif\ifarxiv
\arxivtrue 

\ifarxiv
  \documentclass[11pt,a4paper]{article}
\else
  \documentclass[openacc]{rsproca_new}
\fi
\ifarxiv
  \usepackage[margin=1in]{geometry}
  \usepackage{etoolbox}
  \usepackage{amsmath,amssymb,graphicx,cite}
  \date{}
  \makeatletter
  \newcommand{\@rsaddress}{}
  \newcommand{\@rscorres}{}
  \newcommand{\@rskeywords}{}
  \newcommand{\@rssubject}{}

  \renewcommand{\author}[1]{%
    \gdef\@author{\parbox{0.95\textwidth}{\centering\def\and{\unskip,\quad}#1}}%
  }
  \newcommand{\address}[1]{\gdef\@rsaddress{#1}}
  \newcommand{\corres}[1]{\gdef\@rscorres{#1}}
  \newcommand{\keywords}[1]{\gdef\@rskeywords{#1}}
  \newcommand{\subject}[1]{\gdef\@rssubject{#1}}
  \newcommand{\email}[1]{\texttt{#1}}
  \newcommand{\titlehead}[1]{}
  \newcommand{\rsbreak}{}
  \newcommand{\absbreak}{}
  \BeforeBeginEnvironment{abstract}{%
    \maketitle
    \vspace{-1em}%
    \begin{center}
      \small
      \ifdefempty{\@rsaddress}{}{\@rsaddress\par}%
      \ifdefempty{\@rscorres}{}{\vspace{0.4em}\footnotesize Correspondence: \@rscorres\par}%
    \end{center}
    \global\let\maketitle\relax
  }
  \AfterEndEnvironment{abstract}{%
    \ifdefempty{\@rskeywords}{}{%
      \begin{quote}\small\textbf{Keywords:} \@rskeywords\end{quote}%
    }%
  }

  \newcommand{\ack}[1]{\paragraph*{Acknowledgements.} #1}
  
  \makeatother
\fi

\usepackage{fix-cm}
\usepackage{graphicx}
\usepackage{cool}
\usepackage{hyperref}
\usepackage{amssymb}
\usepackage{mathtools}
\usepackage{stmaryrd}
\usepackage{amsmath}
\usepackage{multirow}
\usepackage{caption}
\usepackage{subcaption}
\usepackage{nicematrix}
\usepackage{tikz}
\usepackage{tikzscale}
\usetikzlibrary{arrows.meta, decorations.pathmorphing}

\definecolor{waterblue}{RGB}{0, 114, 206}
\definecolor{piezopink}{RGB}{250, 200, 204}
\definecolor{subblue}{RGB}{156, 192, 255}
\definecolor{elecgold}{RGB}{252, 200, 110}

\renewcommand{\Re}{\mathrm{Re}}

\newcommand{\upi}{\mathrm{i}}

\newcommand{\w}{\mathrm{w}}

\newcommand{\q}{\mathrm{q}}
\newcommand{\vo}{\mathrm{v}}

\newcommand{\jump}[1]{\llbracket#1\rrbracket}

\titlehead{Research}

\begin{document}

\title{Three-dimensional hydroelectromechanical modelling and shape optimisation of submerged piezoelectric wave energy converters}

\author{Zachary J. Wegert$^{1}$, Ben Wilks$^{2,3}$, Michael H. Meylan$^{3}$, Ngamta Thamwattana$^{3}$ and Vivien J. Challis$^{1}$}

\address{$^{1}$School of Mathematical Sciences, Queensland University of Technology, Brisbane QLD 4001, Australia\\
$^{2}$School of Mathematical Sciences, Adelaide University, Mawson Lakes SA 5095, Australia\\
$^{3}$School of Computer and Information Sciences, University of Newcastle, Callaghan NSW 2308, Australia}

\subject{ocean engineering, mathematical modelling}


\corres{Zachary J. Wegert\\
\email{wegert@qut.edu.au}}

\begin{abstract}
We present a three-dimensional, fully coupled hydroelectromechanical model for submerged piezoelectric wave energy converters. The model is derived for a flat plate with a piecewise-smooth boundary and consisting of a general elastic substrate material and general piezoelectric material layers. The model can accommodate non-standard material symmetries, anisotropy, and new device geometries and configurations. The model is solved using an expansion in dry modes as was recently developed for solving the wave scattering problem for submerged anisotropic elastic plates. We present numerical investigations showing the impact of different boundary conditions and incident wave angles, and a preliminary investigation of shape optimisation to improve power generation. The shape optimisation study shows that tailoring the geometry of a piezoelectric wave energy converter to a specific incident wave period can substantially improve power output compared to a reference design. \absbreak We further demonstrate that an array of piezoelectric wave energy converters, each optimised for a distinct incident wave period, achieves significant broadband power generation. Our open-source code is provided at \url{https://github.com/zjwegert/SemiAnalyticWECs.jl}.
\end{abstract}

\rsbreak
\maketitle

\section{Introduction}

Piezoelectric wave energy converters (PWECs) have been the subject of extensive research due to their potential for harvesting the energy present in ocean waves \cite{Review_Kiran_etal2020,Review_Liu_etal2023}. 
The fully coupled modelling of PWECs was first considered by Renzi~\cite{renzi2016hydroelectromechanical} for the case of one-dimensional beams immersed in a two-dimensional fluid. The Renzi model combines hydrodynamics, structural mechanics, and piezoelectric effects to describe how a flexible plate containing piezoelectric layers converts ocean wave energy into electricity. Renzi's model has been extensively explored, including the cases of surface-mounted plates \cite{Meylan_Challis_Thamwattana_Wegert_Wilks_2025,Wegert_Wilks_Thamwattana_Challis_Koley_Meylan_2026}, an undulated seabed \cite{Vipin_Koley_2022,Trivedi_Koley_2023b}, and mounting to a floating breakwater \cite{Zheng_etal2021}. The extension of Renzi's model to a three-dimensional fluid has not yet been considered even though such an extension is important for the accurate modelling and design of PWECs. As such, in this paper we extend the fully coupled hydroelectromechanical model to a three-dimensional fluid with an immersed two-dimensional piezoelectric bimorph plate. The derivation can incorporate arbitrary properties of the piezoelectric material and elastic substrate, as well as an arbitrary, piecewise-smooth shape of the submerged plate. The latter is particularly advantageous because it enables exploration of how the shape of a PWEC could be designed to obtain increased power generation.

Shape and topology optimisation techniques enable the solution of PDE-constrained optimisation problems in which the domain itself is the optimisation variable. These types of problems and the corresponding numerical methods are key design tools in engineering and physics, with applications spanning solid mechanics, electromagnetism, fluid dynamics, and multiphysics systems \cite{Allaire_Dapogny_Jouve_2021}. In the context of WECs, almost all design optimisation works to-date have considered gradient-free geometric optimisation, in which a few geometric parameters (e.g. radius, position) are the optimisation variables \cite{Garcia-Teruel_Forehand_2021,Shadmani_Nikoo_Gandomi_Chen_Nazari_2024}. Gradient-free shape optimisation of non-piezoelectric, planar pressure differential WECs was considered by Esmaeilzadeh and Alam~\cite{Esmaeilzadeh_Alam_2019}. The feasible family of geometries was parameterised in polar coordinates with an angular Fourier expansion of the radius. The current authors are not aware of any previous work that considers the more general case of topology optimisation, in which the topology of a WEC is allowed to vary. For PWEC design, the lack of a three-dimensional hydroelectromechanical model has meant that neither shape nor topology optimisation have been considered in the literature. In this paper we conduct a preliminary investigation to answer the question: \textit{can shape optimisation yield meaningfully improved PWEC designs?} The goal of this question is to elucidate whether the intellectual investment required to apply more sophisticated shape and topology optimisation methods to PWEC design is likely to be worthwhile.

Hydroelectromechanical modelling of PWECs is, by nature, a multiphysics system involving two-way interactions between the fluid and piezoelectric structure. In this context, robust computational methods are required that can reliably handle geometries of arbitrary shape as well as the complex constitutive behaviour introduced by piezoelectricity. Recently, Wilks et al.~\cite{wilks2025waterwavescatteringsurfacemounted} developed computational techniques to solve the problem of water wave scattering by rectangular, surface-mounted elastic plates. The approach was subsequently extended to the case of submerged elastic plates of arbitrary shape using a boundary integral equation and constant panel method for the fluid part, and a Rayleigh–Ritz method (rectangular geometries) or finite element method (arbitrarily shaped geometries) for the plate dry modes \cite{wilks2026_submerged_plate}. In this paper we use the method of Wilks et al.~\cite{wilks2026_submerged_plate} to solve the PWEC three-dimensional hydroelectromechanical model, which amounts to replacing the real-valued rigidity tensor with the complex-valued tensor that appears in our model. The computational method can readily be used for our investigation of shape optimisation because it handles arbitrarily-shaped plates. 

The outline of the remainder of this paper is as follows. In \S\ref{sec: modelling}, we derive the three-dimensional mathematical model for the PWEC, as well as expressions for the power generated by the device in the near field and far field. In \S\ref{sec: model_solutions}, we describe the numerical methods used to solve the three-dimensional hydroelectromechanical model and present numerical results for different boundary conditions and incident wave angles. In \S\ref{sec: shape_optim}, we consider the gradient-free shape optimisation of PWECs to improve power generation. In \S\ref{sec: conclusions}, we discuss conclusions and future work. Our implementation that solves the hydroelectromechanical equations and performs preliminary shape optimisation of PWECs is open source and available at \href{https://github.com/zjwegert/SemiAnalyticWECs.jl}{SemiAnalyticWECs.jl}.

\section{Mathematical modelling}\label{sec: modelling}

\begin{figure}
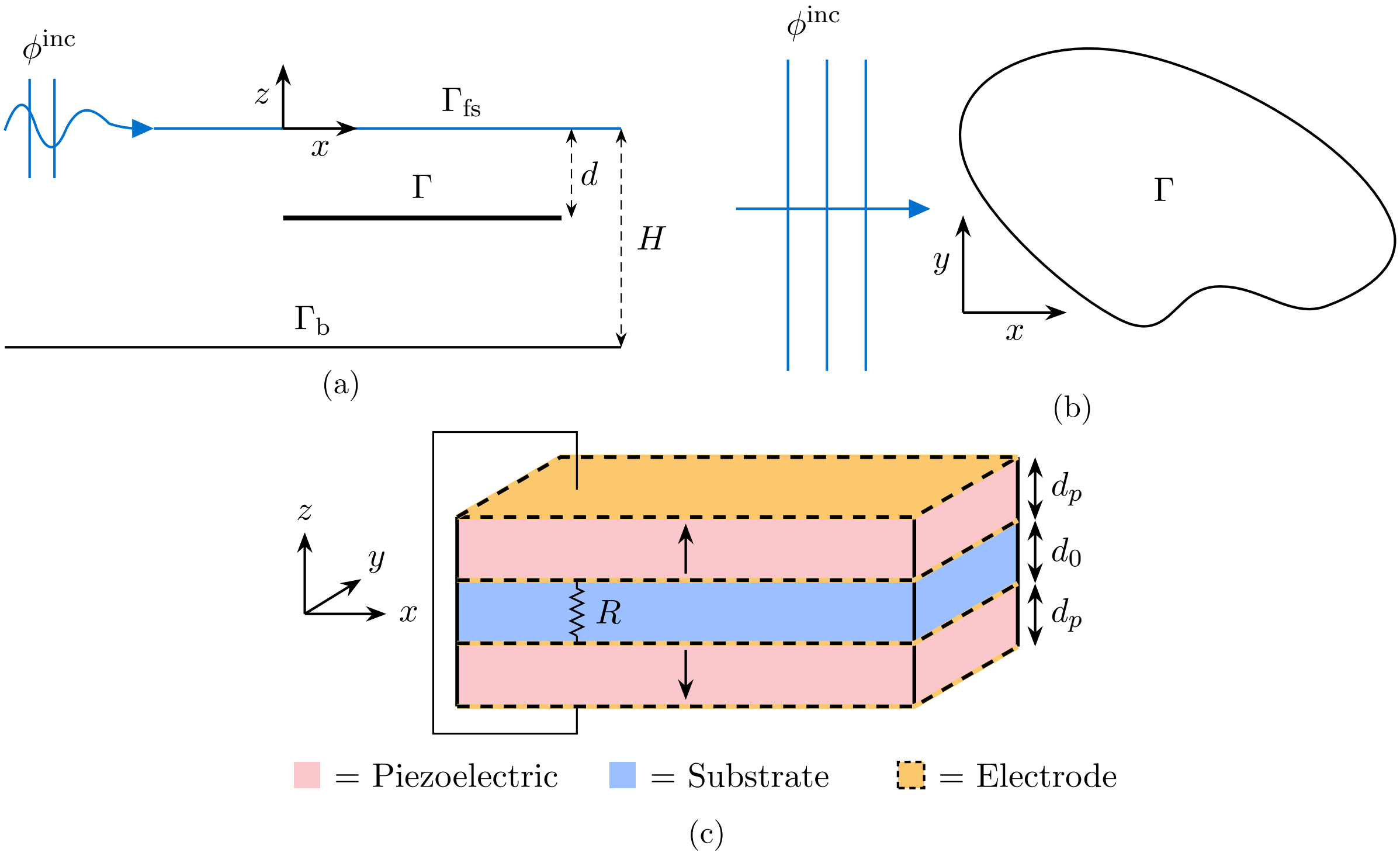

    \centering
    \begin{subfigure}[c]{0.48\textwidth}
        \includegraphics[width=1\linewidth]{figures/fig1a.tikz}
        \caption{}
        \label{fig:1a}
    \end{subfigure}
    \hfill
    \begin{subfigure}[c]{0.48\textwidth}
        \includegraphics[width=\linewidth]{figures/fig1b.tikz}
        \caption{}
        \label{fig:1b}
    \end{subfigure}
    \begin{subfigure}{0.6\textwidth}
        \includegraphics[width=\linewidth]{figures/fig1c.tikz}
        \caption{}
        \label{fig:1c}
    \end{subfigure}
    \caption{(a) Side and (b) plan views of a submerged PWEC as modelled in this paper (recreated from \cite{wilks2026_submerged_plate}). The views show an incident wave parallel to the $x$-axis.  (c) Visualisation of the bimorph structure of the PWEC. The poling direction of each piezoelectric layer as used in the numerical examples is indicated by the arrows.}
    \label{fig:1}
\end{figure}

\subsection{Equations of motion for the fluid}
Suppose that the fluid occupies the region $\Omega\setminus\Gamma$ with $\Omega=\mathbb{R}^2\times(-H,0)$ where $\Gamma$ is a flat, two-dimensional surface embedded in $\Omega$ at $z=-d$ representing the PWEC. The seabed $\Gamma_{\rm b}$ and free surface $\Gamma_{\rm fs}$ are located at $z=-H$ and $z=0$, respectively (\autoref{fig:1a}--\ref{fig:1b}). Assuming that the fluid is inviscid and incompressible with irrotational motion, the flow field $\boldsymbol{u}(x,y,z,t)$ has the form $\boldsymbol{u}=\nabla\Phi$, where $\Phi(x,y,z,t)$ is the velocity potential that satisfies Laplace's equation. Using linear wave theory \cite{Linton2001}, $\Phi$ satisfies the following equations:
\begin{subequations}
\begin{align}
    \Delta\Phi&=0&&\text{in }\Omega\setminus\Gamma,\label{eqn: laplace}\\
    \partial_t\zeta&=\partial_z\Phi&&\text{on }\Gamma_\mathrm{fs},\label{eqn: kinematic}\\
    \partial_t\Phi+g\zeta&=0&&\text{on }\Gamma_\mathrm{fs},\label{eqn: dynamic}\\
    \partial_z\Phi&=0&&\text{on }\Gamma_\mathrm{b},\label{eqn: seabed}
\end{align}
\end{subequations}
where $\Delta$ is the three-dimensional Laplacian operator, $\zeta$ is the free-surface displacement, and $g$ is acceleration due to gravity. \autoref{eqn: kinematic} and \autoref{eqn: dynamic} are the linearised kinematic and dynamic free surface conditions, respectively, and \autoref{eqn: seabed} is the free-slip condition on the seabed.

Assuming that motion is time harmonic with angular frequency $\omega$, $\Phi$ and $\zeta$ can be written as 
\begin{subequations}
\begin{align}
\Phi(x,y,z,t)&=\Re\{\phi(x,y,z)e^{-\upi\omega t}\},\label{eqn: phi harm}\\
\zeta(x,y,t)&=\Re\{\hat\zeta(x,y)e^{-\upi\omega t}\},\label{eqn: zeta harm}
\end{align}
\end{subequations}
where $\Re$ denotes the real part and $\phi$ and $\hat\zeta$ are the complex-valued potential and free-surface displacement, respectively. Using these forms for $\Phi$ and $\zeta$, \autoref{eqn: laplace}--\autoref{eqn: seabed} can be reduced to a problem only in $\phi$, i.e., 
\begin{subequations}\label{eqn: fluid part}
\begin{align}
    \Delta\phi&=0&&\text{in }\Omega\setminus\Gamma,\\
    \partial_z\phi&=\alpha\phi&&\text{on }\Gamma_{\rm fs},\\
    \partial_z\phi&=0&&\text{on }\Gamma_{\rm b},
\end{align}
\end{subequations}
where $\alpha=\omega^2/g$. Finally, to complete the system, $\phi$ must satisfy the Sommerfeld radiation condition
\begin{align}\label{eqn: sommer}
    \sqrt{r}(\partial_r-\upi k)(\phi-\phi^{\mathrm{inc}})&\to 0&\text{as }r\to\infty, \quad -H<z<0,
\end{align}
where $r=\sqrt{x^2+y^2}$, $k$ is the positive real solution of $k\tanh kH=\alpha$ and $\phi^{\mathrm{inc}}$ is a prescribed planar incident wave given by
\begin{equation}
\phi^{\rm inc}(r,\theta,z)=-\frac{\upi gA}{\omega\cosh(kH)}\cosh(k(z+H))e^{\upi kr\cos(\theta-\chi)},
\end{equation}
where $\theta$ is the polar angle, $A$ is the incident wave amplitude and $\chi$ is the incident wave angle. In the same way as \autoref{eqn: phi harm}, this complex-valued potential for the incident waves gives a real waveform that is time-harmonic with angular frequency $\omega$ and period $T=2\pi/\omega$. 

\subsection{Equations of motion for the plate}

\subsubsection{Constitutive laws}
In the following, we generalise the constitutive laws of Renzi~\cite{renzi2016hydroelectromechanical} and Wegert et al.~\cite{Wegert_Wilks_Thamwattana_Challis_Koley_Meylan_2026} to the case of a two-dimensional plate under plane-stress conditions. The bimorph structure of the PWEC is as shown in \autoref{fig:1c}.  We assume that the substrate is linear elastic with stiffness described by the tensor $\overline C_{ijkl}^0$. For the piezoelectric plates, we assume that the behaviour is linear and that it is described by the piezoelectric material tensors, i.e., a stiffness tensor $\overline C_{ijkl}^E$, a piezoelectric coupling tensor $\overline e_{ijk}$, and a dielectric tensor $\overline \kappa^\varepsilon_{ij}$. For generality, we make no assumption on the symmetries for the linear elastic material and piezoelectric material. Furthermore, we make no assumptions as to whether the material properties are constant or spatially-varying fields. We do not show explicit spatial dependence for brevity, and note that there is no spatial variation in the material properties in our numerical examples.

The constitutive law for piezoelectricity in stress-charge form is given by 
\begin{subequations}
\begin{align}
    \sigma_{ij} &= \overline C_{ijkl}^E \varepsilon_{kl} - \overline e_{kij} E_k,\\
D_i &= \overline e_{ijk}\varepsilon_{jk} + \overline \kappa_{ij}^\varepsilon E_j,
\end{align}
\end{subequations}
where $\sigma_{ij}$ is the stress tensor, $\varepsilon_{ij}$ is the strain tensor, $E_i$ is the electric field vector, and $D_i$ is the electric displacement vector, with $i,j,k,l \in\{1,2,3\}$. Unless otherwise stated, we use the Einstein summation notation. In Voigt notation, we can represent these tensors as matrices, i.e., $\overline{\boldsymbol{C}}^E$, $\overline{\boldsymbol{e}}$, and $\overline{\boldsymbol{\kappa}}^\varepsilon$. The constitutive laws can then be written as
\begin{subequations}
\begin{align}
    &\boldsymbol{\sigma}=\overline{\boldsymbol{C}}^E\boldsymbol{\varepsilon}-\overline{\boldsymbol{e}}^\intercal\boldsymbol{E},\label{eqn: sigma voigt}\\
    &\boldsymbol{D}=\overline{\boldsymbol{e}}\boldsymbol{\varepsilon}+\overline{\boldsymbol{\kappa}}^\varepsilon\boldsymbol{E},\label{eqn: D voigt}
\end{align}
\end{subequations}
where
\begin{equation}
    \boldsymbol{\varepsilon}=(\varepsilon_{11},\varepsilon_{22},\varepsilon_{33},2\varepsilon_{23},2\varepsilon_{13},2\varepsilon_{12}),
\end{equation}
\begin{equation}
    \boldsymbol{\sigma}=(\sigma_{11},\sigma_{22},\sigma_{33},\sigma_{23},\sigma_{13},\sigma_{12}),
\end{equation}
and $\boldsymbol{E}$ and $\boldsymbol{D}$ are the electric field and electric displacement vectors.

Since $\Gamma$ is modelled as a thin plate and we assume that the electrodes cover the entire bottom and top of each piezoelectric layer, we can apply plane-stress conditions
\begin{equation}\label{eqn: planestress}
    \sigma_{13}=\sigma_{23}=\sigma_{33}=0,
\end{equation}
and electrical conditions
\begin{equation}\label{eqn: electric cond}
    E_{1}=E_2=0.
\end{equation}
Rewriting \autoref{eqn: sigma voigt} in block form with reordering to isolate $\sigma_{33}$, $\sigma_{23}$ and $\sigma_{13}$ gives
\begin{equation}
\begin{aligned}
    \begin{pNiceArray}{c}[cell-space-limits=3pt]
  \sigma_{11}\\
  \sigma_{22}\\
  \sigma_{12}\\
  \hline
  \sigma_{33}\\
  \sigma_{23}\\
  \sigma_{13}
  \end{pNiceArray}&=
  \begin{pNiceArray}{ccc|ccc}[cell-space-limits=3pt]
          \overline C^E_{1111} & \overline C^E_{1122} & \overline C^E_{1112} & \overline C^E_{1133} & \overline C^E_{1123} & \overline C^E_{1113} \\
          \overline C^E_{1122} & \overline C^E_{2222} & \overline C^E_{2212} & \overline C^E_{2233} & \overline C^E_{2223} & \overline C^E_{2213} \\
          \overline C^E_{1112} & \overline C^E_{2212} & \overline C^E_{1212} & \overline C^E_{1233} & \overline C^E_{1223} & \overline C^E_{1213} \\\hline
          \overline C^E_{1133} & \overline C^E_{2233} & \overline C^E_{1233} & \overline C^E_{3333} & \overline C^E_{3323} & \overline C^E_{3313} \\
          \overline C^E_{1123} & \overline C^E_{2223} & \overline C^E_{1223} & \overline C^E_{3323} & \overline C^E_{2323} & \overline C^E_{2313} \\
          \overline C^E_{1113} & \overline C^E_{2213} & \overline C^E_{1213} & \overline C^E_{3313} & \overline C^E_{2313} & \overline C^E_{1313}
    \end{pNiceArray}
\begin{pNiceArray}{c}[cell-space-limits=3pt]
    \varepsilon_{11}\\
    \varepsilon_{22}\\
    {2\varepsilon_{12}}\\
    \hline
    {\varepsilon_{33}}\\
    2\varepsilon_{23}\\
    2\varepsilon_{13}
\end{pNiceArray}\\&\quad\quad-
\begin{pNiceArray}{ccc|ccc}[cell-space-limits=3pt]
    \overline e_{111} & \overline e_{122} & \overline e_{112} & \overline e_{133} & \overline e_{123} & \overline e_{113}\\
    \overline e_{211} & \overline e_{222} & \overline e_{212} & \overline e_{233} & \overline e_{223} & \overline e_{213}\\
    {\overline e_{311}} & \overline e_{322} & \overline e_{312} & \overline e_{333} & \overline e_{323} & \overline e_{313}
\end{pNiceArray}^\intercal
\begin{pNiceArray}{c}[cell-space-limits=3pt]
    E_1\\
    E_2\\
    E_3
\end{pNiceArray},
\end{aligned}
\end{equation}
or more compactly
\begin{equation}\label{eqn: compact full}
    \begin{pNiceArray}{c}[cell-space-limits=3pt]
  \boldsymbol{\sigma}_A\\\hline
  \boldsymbol{\sigma}_B
  \end{pNiceArray}=
  \begin{pNiceArray}{c|c}[cell-space-limits=3pt]
         \overline{\boldsymbol{C}}_{AA} & \overline{\boldsymbol{C}}_{AB} \\\hline
         \overline{\boldsymbol{C}}_{BA} & \overline{\boldsymbol{C}}_{BB}
    \end{pNiceArray}
\begin{pNiceArray}{c}[cell-space-limits=3pt]
    \boldsymbol{\varepsilon}_{A}\\
    \hline
    \boldsymbol{\varepsilon}_{B}\\
\end{pNiceArray}-
\begin{pNiceArray}{c|c}[cell-space-limits=3pt]
    \overline{\boldsymbol{e}}_{1A} & \overline{\boldsymbol{e}}_{1B} \\
    \overline{\boldsymbol{e}}_{2A} & \overline{\boldsymbol{e}}_{2B} \\
    \overline{\boldsymbol{e}}_{3A} & \overline{\boldsymbol{e}}_{3B}
\end{pNiceArray}^\intercal 
\begin{pNiceArray}{c}[cell-space-limits=3pt]
    E_1\\
    E_2\\
    E_3
\end{pNiceArray}.
\end{equation}
Note that in the above $\overline{\boldsymbol{e}}_{iA}=(\overline e_{i11},\overline e_{i22},\overline e_{i12})$, and $\overline{\boldsymbol{e}}_{iB}=(\overline e_{i33},\overline e_{i23},\overline e_{i13})$.

Applying the plane-stress and electrical conditions, $\boldsymbol{\sigma}_B=\boldsymbol{0}$ and $E_1=E_2=0$, respectively. \autoref{eqn: compact full} becomes
\begin{subequations}
\begin{align}
    \boldsymbol{\sigma}_A&=\overline{\boldsymbol{C}}_{AA}\boldsymbol{\varepsilon}_A+\overline{\boldsymbol{C}}_{AB}\boldsymbol{\varepsilon}_B-\overline{\boldsymbol{e}}_{3A}^\intercal E_3,\label{eqn: sub}\\
    \boldsymbol{0}&=\overline{\boldsymbol{C}}_{BA}\boldsymbol{\varepsilon}_A+\overline{\boldsymbol{C}}_{BB}\boldsymbol{\varepsilon}_B-\overline{\boldsymbol{e}}_{3B}^\intercal E_3.\label{eqn: to rearrange}
\end{align}
\end{subequations}
Rearranging \autoref{eqn: to rearrange} for $\boldsymbol{\varepsilon}_B$ and substituting into \autoref{eqn: sub} gives
\begin{equation}
     \boldsymbol{\sigma}_A={\boldsymbol{C}}^E\boldsymbol{\varepsilon}_A-{\boldsymbol{e}}^\intercal_3 E_3,
\end{equation}
where $\boldsymbol{C}^E=\overline{\boldsymbol{C}}_{AA}-\overline{\boldsymbol{C}}_{AB}\overline{\boldsymbol{C}}_{BB}^{-1}\overline{\boldsymbol{C}}_{BA}$ and ${\boldsymbol{e}}_{3}=\overline{\boldsymbol{e}}_{3A}-\overline{\boldsymbol{e}}_{3B}\overline{\boldsymbol{C}}_{BB}^{-1}\overline{\boldsymbol{C}}_{BA}$. Substituting \autoref{eqn: sub} into \autoref{eqn: D voigt} gives the corresponding expression for $D_3$:
\begin{equation}
    D_3=\boldsymbol{e}_3\boldsymbol{\varepsilon}_{A}+ \kappa_{33}^\varepsilon E_3,
\end{equation}
where ${\kappa}_{33}^\varepsilon=\overline{\kappa}_{33}^\varepsilon+\overline{\boldsymbol{e}}_{3B}\overline{\boldsymbol{C}}_{BB}^{-1}\overline{\boldsymbol{e}}_{3B}^\intercal$. Similar expressions can be found for $D_i$ ($i=1,2$) as well as $\boldsymbol{e}_{i}$ and $\boldsymbol{\kappa}^\varepsilon_{i3}$. However, these expressions are not needed because only $D_3$ contributes to accumulation of charge on the electrodes. 

Denoting the components of $\boldsymbol{C}^E$ and $\boldsymbol{e}_3$ by $C^E_{pq}$ and $e_{3p}$, respectively, with $p, q\in\{1,2,3\}$, we can transform these expressions from Voigt notation into tensor notation as 
\begin{subequations}
\begin{align}
    \sigma_{\alpha\beta}&=C^E_{\alpha\beta\gamma\delta}\varepsilon_{\gamma\delta}-e_{3\alpha\beta}E_3 \label{eqn: constitutive top plate},\\
    D_3&=e_{3\alpha\beta}\varepsilon_{\alpha\beta}+\kappa^\varepsilon_{33} E_3,\label{eqn: constitutive top plate charge}
\end{align}
\end{subequations}
where $C^E_{\alpha\beta\gamma\delta}\leftrightarrow {C}^E_{pq}$, $e_{3\alpha\beta}\leftrightarrow {e}_{3p}$ with $11\leftrightarrow1$, $22\leftrightarrow2$, and $12\leftrightarrow3$. Here, $\alpha,\beta,\gamma,\delta\in\{1,2\}$ denote the coordinate indices on $\Gamma$, which correspond to $x$ and $y$. The constitutive law for the elastic substrate under plane-stress conditions can be written as
\begin{equation}\label{eqn: constitutive substrate}
    \sigma_{\alpha\beta}=C^0_{\alpha\beta\gamma\delta}\varepsilon_{\gamma\delta},
\end{equation}
where $C_{\alpha\beta\gamma\delta}^0$ is the in-plane stiffness tensor. The expression for $C_{\alpha\beta\gamma\delta}^0$ can be found by following a similar, albeit standard, procedure to the above. 

Finally, for the bottom piezoelectric layer, we take
\begin{subequations}
\begin{align}
    \sigma_{\alpha\beta}&=C^E_{\alpha\beta\gamma\delta}\varepsilon_{\gamma\delta}+e_{3\alpha\beta}E_3\label{eqn: constitutive bottom plate},\\
    D_3&=-e_{3\alpha\beta}\varepsilon_{\alpha\beta}+\kappa^\varepsilon_{33} E_3\label{eqn: constitutive bottom plate charge}.
\end{align}
\end{subequations}
This corresponds to a coordinate transformation of the piezoelectric material tensors of the form $(x',y',z')\coloneqq-(x,y,z)$. This coordinate transformation can accommodate the vertical and oppositely-poled case (as visualised in \autoref{fig:1c}) as well as a non-standard, rotated poling angle rotation as explored by Wegert et al.~\cite{Wegert_Wilks_Thamwattana_Challis_Koley_Meylan_2026}.

\subsubsection{Circuiting}\label{sec: circuiting}
The piezoelectric bimorph patch shown in \autoref{fig:1c} is connected in series through an elastic substrate. As noted above, because electrodes cover the entire top and bottom of each piezoelectric layer, the electric field does not vary in $z$ and $E_1=E_2=0$. The voltage across a piezoelectric patch situated at $(x,y)$ can therefore be computed as
\begin{equation}
    V_p(x,y,t)=-\int_\gamma\boldsymbol{E}(x,y,t)\cdot\mathrm{d}\boldsymbol{r}=-E_3(x,y,t)d_p,
\end{equation}
where $\boldsymbol{r}$ parametrises the curve $\gamma$ that connects the bottom and top electrodes on either side of a single piezoelectric layer \cite{renzi2016hydroelectromechanical}, and $d_p$ is the thickness of the layer. The voltage $V(x,y,t)$ across the resistor is equal to the sum of the voltages across the two piezoelectric layers and is therefore 
\begin{equation}\label{eqn: circuit 1}
    V(x,y,t)=-2E_3(x,y,t)d_p,
\end{equation}
where we have assumed that the layers are identical up to the coordinate transformation used to write the consitutive law for the bottom layer.

\subsubsection{Bending}
We model pure bending using Kirchhoff plate theory under the assumptions that the layers of the bimorph are perfectly bonded, that the plate is thin, and that mid-plane membrane strains can be neglected. The equation of motion is given by \cite{Reddy_2006}
\begin{equation}\label{eqn: bending}
    \partial_{\alpha}\partial_{\beta}M_{\alpha\beta}-I_b\partial^2_tW=-\Psi,
\end{equation}
where, in this case, $\partial_1\coloneqq{\partial}/{\partial x}$ and $\partial_2\coloneqq{\partial}/{\partial y}$;
\begin{equation}\label{eqn: moments}
    M_{\alpha\beta}=\int_{-d_b/2}^{d_b/2}z\sigma_{\alpha\beta}~\mathrm{d}z,
\end{equation}
are the moments; $d_b=d_0+2d_p$ is the total thickness of the bimorph plate where $d_0$ and $d_p$ are the thickness of the substrate and piezoelectric layers, respectively; $W(x,y,t)$ is the out-of-plane displacement; $\Psi(x,y,t)$ is the surface load; and $I_b$ is the surface density, given by
\begin{equation}
    I_b=\int_{-d_b/2}^{d_b/2}\rho(z)~\mathrm{d}z.
\end{equation}
Under the assumption that the material densities are constant within each layer, $I_b=\rho_0d_0+2\rho_pd_p$, where $\rho_0$ and $\rho_p$ are the densities of the elastic and piezoelectric materials, respectively. In this regime, the strain is related to the out-of-plane displacement via
\begin{equation}\label{eqn: strain}
    \varepsilon_{\alpha\beta}=-z\partial_\alpha\partial_\beta W.
\end{equation}
Substituting \autoref{eqn: strain} and \autoref{eqn: circuit 1} into \autoref{eqn: constitutive top plate} and \autoref{eqn: constitutive substrate}, we obtain the stress in the top piezoelectric layer and substrate as
\begin{equation}\label{eqn: pz top stress}
    \sigma_{\alpha\beta}=-zC^E_{\alpha\beta\gamma\delta}\partial_\gamma\partial_\delta W-\frac{e_{3\alpha\beta}}{2d_p}V,
\end{equation}
and
\begin{equation}\label{eqn: substrate stress}
    \sigma_{\alpha\beta}=-zC^0_{\alpha\beta\gamma\delta}\partial_\gamma\partial_\delta W,
\end{equation}
respectively. A similar expression to \autoref{eqn: pz top stress} can be written for the bottom layer. Substituting \autoref{eqn: substrate stress} as well as \autoref{eqn: pz top stress} and the expression for the bottom layer into \autoref{eqn: moments} and evaluating the integral gives
\begin{equation}\label{eqn: moment sub}
    M_{\alpha\beta}=-B_{\alpha\beta\gamma\delta}\partial_\gamma\partial_\delta W+\eta_{\alpha\beta}V,
\end{equation}
where the tensors $B_{\alpha\beta\gamma\delta}$ and $\eta_{\alpha\beta}$ are defined to be
\begin{subequations}
\begin{align}
    B_{\alpha\beta\gamma\delta}&\coloneqq{\frac{d_0^3}{12}}C^0_{\alpha\beta\gamma\delta}+2d_p\left(\frac{d_p^2}{3}+\frac{d_0d_p}{2}+\frac{d_0^2}{4}\right)C^E_{\alpha\beta\gamma\delta},\\
    \eta_{\alpha\beta}&\coloneqq\frac{1}{2}(d_0+d_p)e_{3\alpha\beta}.
\end{align}
\end{subequations}
Substituting \autoref{eqn: moment sub} into \autoref{eqn: bending} and multiplying by $-1$ then gives
\begin{equation}\label{eqn: bending2}
    \partial_{\alpha}\partial_{\beta}(B_{\alpha\beta\gamma\delta}\partial_\gamma\partial_\delta W)-\partial_{\alpha}\partial_{\beta}(\eta_{\alpha\beta}V)+I_b\partial^2_tW=\Psi.
\end{equation}

\subsubsection{Charge}
To derive the equation governing the charge in the system, we consider the charge on the top piezoelectric layer. Note that because the system is in series, the charge in each layer will be identical.  

Substituting \autoref{eqn: strain} and \autoref{eqn: circuit 1} into \autoref{eqn: constitutive top plate charge} gives
\begin{equation}
    D_3=-ze_{3\alpha\beta}\partial_{\alpha}\partial_\beta W-CV,
\end{equation}
where we define the electrical surface capacitance $C\coloneqq\frac{\kappa^\varepsilon_{33}}{2d_p}$. Next, because we assume that the plate is thin, we can approximate the bending strain with the average bending strain in the piezoelectric layer \cite{Erturk_Inman_2008}, i.e.,
\begin{equation}
    D_3\approx-\frac{1}{2}(d_0+d_p)e_{3\alpha\beta}\partial_{\alpha}\partial_\beta W-CV.
\end{equation}
The charge accumulated over each layer is then
\begin{equation}
    \hat{Q}=\int_A\boldsymbol{D}\cdot\boldsymbol{n}~\mathrm{d}A,
\end{equation}
where $A$ is the electrode area \cite{renzi2016hydroelectromechanical}. Denoting the electric charge per unit area by $Q(x,y,t)\coloneqq\frac{\mathrm{d}\hat Q}{\mathrm{d}A}=D_3$, we have
\begin{equation}\label{eqn: charge}
    Q=-\eta_{\alpha\beta}\partial_\alpha\partial_\beta W-CV.
\end{equation}
Finally, Ohm's law gives
\begin{equation}\label{eqn: ohms}
    \partial_tQ=GV,
\end{equation}
where $G$ is the surface conductance with units $\mathrm{S/m^2}$ \cite{renzi2016hydroelectromechanical}.

\subsubsection{Time-harmonic formulation}
Suppose that the motion of the plate, the charge, the voltage, and the surface load are harmonic with angular frequency $\omega$, that is,
\begin{subequations}\label{3D aniso eqn: harm}
\begin{align}
W(x,y,t)&=\Re\{\w(x,y)e^{-\upi\omega t}\},\label{3D aniso eqn: w harm}\\
Q(x,y,t)&=\Re\{\q(x,y)e^{-\upi\omega t}\},\label{3D aniso eqn: q harm}\\
V(x,y,t)&=\Re\{\vo(x,y)e^{-\upi\omega t}\},\label{3D aniso eqn: v harm}\\
\Psi(x,y,t)&=\Re\{\psi(x,y)e^{-\upi\omega t}\}.\label{3D aniso eqn: p harm}
\end{align}
\end{subequations}
where $\w$, $\q$, $\vo$, and $\psi$ are complex-valued displacement, charge, voltage, and surface load, respectively. After substituting \autoref{3D aniso eqn: harm} into \autoref{eqn: charge} and \autoref{eqn: ohms} and rearranging, we obtain
\begin{equation}\label{eqn: voltage}
    \vo(x,y)=\frac{-\omega\eta_{\alpha\beta}}{\omega C+G\upi}\partial_\alpha\partial_\beta \w.
\end{equation}
Next, substituting \autoref{3D aniso eqn: harm} into \autoref{eqn: bending2} and a further substitution of \autoref{eqn: voltage} gives
\begin{equation}\label{eqn: bending3}
    \partial_{\alpha}\partial_{\beta}(B_{\alpha\beta\gamma\delta}\partial_\gamma\partial_\delta \w)+\partial_{\alpha}\partial_{\beta}\left(\frac{\omega\eta_{\alpha\beta}\eta_{\gamma\delta}}{\omega C+G\upi}\partial_\gamma\partial_\delta \w\right){-I_b\omega^2\w}=\psi.
\end{equation}
Combining the first two terms and defining the complex-valued bending rigidity tensor as
\begin{equation}\label{eqn: bending rigidity}
    D_{\alpha\beta\gamma\delta}\coloneqq B_{\alpha\beta\gamma\delta}+\frac{\omega\eta_{\alpha\beta}\eta_{\gamma\delta}}{\omega C+G\upi},
\end{equation}
we can write \autoref{eqn: bending3} as
\begin{equation}\label{eqn: bending!}
\partial_{\alpha}\partial_{\beta}\left(D_{\alpha\beta\gamma\delta}\partial_\gamma\partial_\delta \w\right){-I_b\omega^2\w}=\psi,
\end{equation}
or, equivalently, in vector form
\begin{equation}\label{eqn: bending, vector form!}
\nabla^2_\Gamma:\left(\mathbb{D}:\nabla^2_\Gamma\w\right){-I_b\omega^2\w}=\psi,
\end{equation}
where $\nabla^2_\Gamma$ denotes the Hessian on $\Gamma$, $\mathbb{D}$ denotes the tensor of rank 4 with components given by \autoref{eqn: bending rigidity}, and the symbol $:$ denotes double tensor contraction.

The boundary conditions for $\w$ on the edge(s) of the plate, $\partial\Gamma$, are here considered to be either free, implying
\begin{equation}\label{eqn:free 3d}
\left\{\begin{aligned}
(\mathbb{D}:\nabla_\Gamma^2\w)\cdot\boldsymbol{n}_{\Gamma} &= \boldsymbol{0}\\ (\boldsymbol{\nabla}_\Gamma\cdot(\mathbb{D}:\nabla^2_\Gamma\w))\cdot\boldsymbol{n}_\Gamma &= 0
\end{aligned}\right.
\quad\text{on }\partial\Gamma,
\end{equation}
or simply supported
\begin{equation}\label{eqn:simply-supported 3d}
\left\{\begin{aligned}
\w &= 0\\(\mathbb{D}:\nabla_\Gamma^2\w)\cdot\boldsymbol{n}_{\Gamma}&= \boldsymbol{0}    
\end{aligned}\right.
\quad\text{on }\partial\Gamma,
\end{equation}
or clamped
\begin{equation}\label{eqn:clamped 3d}
 \left\{\begin{aligned}
 \w &= 0\\\partial_{\boldsymbol{n}_{\Gamma}}\w &= 0    
 \end{aligned}\right.
 \quad\text{on }\partial\Gamma,
\end{equation}
or a mixture of these along different portions of the plate boundary. In the above, $\boldsymbol{n}_\Gamma$ denotes the outward normal to $\partial\Gamma$ and $\boldsymbol{\nabla}_\Gamma$ denotes the gradient on $\Gamma$. The latter is the usual gradient operator in $\mathbb{R}^2$ (see \autoref{fig:1}). We note that it is assumed that $\partial\Gamma$ is at least piecewise smooth.

\subsection{The hydroelectromechanical model}
The motion of the fluid and plate are coupled together via the kinematic and dynamic boundary conditions. The kinematic condition, which ensures that velocities are compatible, is given by
\begin{align}\label{eqn: kinematic!}
    \partial_z\phi=-\upi\omega\w\quad\text{on }\Gamma.
\end{align}
Next, because the plate is submerged, the surface load $\psi$ on the plate that appears in \autoref{eqn: bending, vector form!} is given by the pressure difference between the lower and upper faces of the plate, $p_--p_+$, i.e.,
\begin{equation}\label{eqn: bending, vector form 2!}
\nabla^2_\Gamma:\left(\mathbb{D}:\nabla^2_\Gamma\w\right){-I_b\omega^2\w}=-\jump{p}\quad\text{on }\Gamma,
\end{equation}
where $\jump{p}=p_+-p_-$, with $p_-$ and $p_+$ denoting the limits of $p$ as $z\rightarrow-d$ from below and above $\Gamma$, respectively. The pressure from either side can then be computed using the linearised Bernoulli equation
\begin{equation}\label{eqn: bernoulli}
    p=\upi\omega\rho_w\phi-\rho_wgz,
\end{equation}
where $\rho_w$ is the density of the fluid. Applying the jump operator to both sides of \autoref{eqn: bernoulli} gives
\begin{equation}
    \jump{p}=\upi\omega\rho_w\jump{\phi}\quad\text{on }\Gamma,
\end{equation}
where, similarly, $\jump{\phi}=\phi_+-\phi_-$, with $\phi_-$ and $\phi_+$ denoting the limits of $\phi$ as $z\rightarrow-d$ from below and above $\Gamma$, respectively. Substituting this into \autoref{eqn: bending, vector form 2!}, we have the dynamic condition
\begin{equation}\label{eqn: dynamic!}
\nabla^2_\Gamma:\left(\mathbb{D}:\nabla^2_\Gamma\w\right){-I_b\omega^2\w}=-\upi\omega\rho_w\jump{\phi}\quad\text{on }\Gamma.
\end{equation}

In summary, combining \autoref{eqn: fluid part}, \ref{eqn: kinematic!}, \ref{eqn: dynamic!}, and \ref{eqn: sommer}, the hydroelectromechanical model is given by the following equations:
\begin{subequations}\label{eqn: the model}
\begin{align}
    \Delta\phi&=0&&\text{in }\Omega\setminus\Gamma,\label{eqn: the model 1}\\
    \partial_z\phi&=\alpha\phi&&\text{on }\Gamma_{\rm fs},\label{eqn: the model 2}\\
    \partial_z\phi&=0&&\text{on }\Gamma_{\rm b},\label{eqn: the model 3}\\
    \partial_z\phi&=-\upi\omega\w&&\text{on }\Gamma,\label{eqn: the model 4}\\
    \nabla^2_\Gamma:\left(\mathbb{D}:\nabla^2_\Gamma\w\right)-I_b\omega^2\w&=-\upi\omega\rho_w\jump{\phi}&&\text{on }\Gamma,\label{eqn: the model 5}\\
    \sqrt{r}(\partial_r-\upi k)(\phi-\phi^{\mathrm{inc}})&\to 0&&\text{as }r\to\infty, \quad -H<z<0,\label{eqn: the model 6}
\end{align}
\end{subequations}
where both $\phi(x,y,z)$ and $\w(x,y)$ are unknown. Note that for the case where $\Gamma$ extends to infinity in $y$, we can take the system to be invariant in that direction and the above reduces to the two-dimensional problem described by Wegert et al. \cite[equations 59]{Wegert_Wilks_Thamwattana_Challis_Koley_Meylan_2026}. Further nondimensionalisation yields the model of Renzi \cite[equations~3.20--3.24]{renzi2016hydroelectromechanical}.

\subsection{Power generated}

The power generated by the system can be computed in the far field using the generalised optical theorem \cite[equation 8.9.15]{Mei2005} or in the near field using the voltage on $\Gamma$ \cite{Wegert_Wilks_Thamwattana_Challis_Koley_Meylan_2026,renzi2016hydroelectromechanical}. In the far field, the power is given by
\begin{equation}\label{eqn: farfield}
    \mathcal{P}_{\rm ff}=\frac{\rho_wgA^2}{k}C_g\left(-\frac{1}{\pi}\int_0^{2\pi}\lvert f(\theta;\omega)\rvert^2~\mathrm{d}\theta-2\Re(f(\chi;\omega))\right),
\end{equation}
for a particular frequency $\omega$, where $A$ is the incident wave amplitude, $\chi$ is the angle of the incident wave and $f(\theta)$ is the far-field pattern given by
\begin{equation}
    f(\theta;\omega)=\frac{-k^3\sinh(kH)\sinh(k(H-d))}{A\omega(2kH+\sinh(2kH))}\int_\Gamma\llbracket \phi(\mathbf{x^\prime})\rrbracket e^{-\upi k r(\mathbf{x^\prime})\cos(\theta(\mathbf{x}^\prime)-\theta)}~\mathrm{d} S_{\mathbf{x}^\prime}.
\end{equation}
In the near field, the power is given by
\begin{equation}\label{eqn: nearfield}
    \mathcal{P}_{\rm nf}=\frac{G}{2}\int_\Gamma\lvert\vo\rvert^2~\mathrm{d}S=\frac{\omega^2G}{2(G^2+\omega^2C^2)}\int_\Gamma\left\lvert\eta_{\alpha\beta}\partial_\alpha\partial_\beta\w\right\rvert^2~\mathrm{d}S,
\end{equation}
for a particular frequency $\omega$, where we have used \autoref{eqn: voltage}. Agreement between $\mathcal{P}_{\rm ff}$ and $\mathcal{P}_{\rm nf}$ serves as a check of our numerical methods.

\section{Solutions to the hydroelectromechanical model}\label{sec: model_solutions}

In this section we outline the numerical methods used to solve the hydroelectromechanical model derived above, provide the parameters used for our numerical simulations, and present model solutions for a range of boundary conditions and incident wave angles. 

\subsection{Numerical methods}\label{sec:methods}
To solve the hydroelectromechanical model given in \autoref{eqn: the model}, we use the approach of Wilks et al.~\cite{wilks2026_submerged_plate}, which was developed for submerged anisotropic elastic plates.  The problem is solved using an expansion in dry modes, whereby the diffraction and radiation problems are reduced to hypersingular integral equations and solved using a constant panel method. For the case of arbitrarily-shaped plates, the modes and frequencies of vibration are found using a body-fitted continuous/discontinuous finite element method \cite{engel_continuousdiscontinuous_2002} implemented in Gridap \cite{Badia2020,Verdugo2022}. To integrate this with the dry-mode expansion and constant panel method, the resulting modes of vibration are interpolated onto a pixelised geometry that approximates the body-fitted mesh. The numerical method was validated in \cite{wilks2026_submerged_plate}. For further details, we refer to \cite{wilks2026_submerged_plate} and previous work in \cite{wilks2025waterwavescatteringsurfacemounted,Wegert_Wilks_Thamwattana_Challis_Koley_Meylan_2026}.

Extending the method of \cite{wilks2026_submerged_plate} to the hydroelectromechanical model derived in above is equivalent to replacing the rigidity tensor in the formulation of \cite{wilks2026_submerged_plate} with the complex-valued tensor $\mathbb{D}$ that appears in \autoref{eqn: the model 5} and has components given by \autoref{eqn: bending rigidity}.

\subsection{Setup and material parameters}
In all our numerical experiments, we take the depth of the fluid to be $H=10\,\mathrm{m}$, the depth of submergence to be $d=2\,\mathrm{m}$, and the incident wave amplitude to be $A=1\,\mathrm{m}$. In \autoref{sec: bcs} and \autoref{sec: chi} we take the PWEC to be square with dimensions $3\,\mathrm{m}\times 3\,\mathrm{m}$.

For the elastic substrate, we use the material values for silicone rubber with a Young's modulus of $E_0=3.2\times10^6\,\textrm{Pa}$, a Poisson's ratio of $\nu_0=0.49$, and a density of $\rho_0=1,250\,\textrm{kg\,m}^{-3}$ \cite{tanaka_experimental_2015}. Under plane stress assumptions, $E_0$ and $\nu_0$ can be used to construct the stiffness tensor $C^0_{\alpha\beta\gamma\delta}$ in \autoref{eqn: constitutive substrate} using standard definitions. The thickness of the substrate is taken to be $d_0=0.01$\,m.

For the piezoelectric layers, we use the material properties for $z$-poled PZT-5H reported by Yang~\cite[Appendix 4]{YangIntroPZ}. In Voigt notation, these are given by
\begin{subequations}
\begin{align}
    \overline{\boldsymbol{C}}^E &= \begin{pmatrix}
        12.6&7.95&8.41&0&0&0\\
7.95&12.6&8.41&0&0&0\\
8.41&8.41&11.70&0&0&0\\
0&0&0&2.30&0&0\\
0&0&0&0&2.3&0\\
0&0&0&0&0&2.33
    \end{pmatrix}\times10^{10}\,\mathrm{N\,m^{-2}},\\
\overline{\boldsymbol{e}}&=\begin{pmatrix}
    0&0&0&0&17&0\\
0&0&0&17&0&0\\
-6.5&-6.5&23.3&0&0&0
\end{pmatrix}\,\mathrm{C\,m^{-2}},\\
\overline{\boldsymbol{\kappa}}^\varepsilon&=\begin{pmatrix}
    1700\epsilon_0&0&0\\
0&1700\epsilon_0&0\\
0&0&1470\epsilon_0
\end{pmatrix},
\end{align}
\end{subequations}
where $\epsilon_0=8.854\times10^{-12}\,\mathrm{F\,m^{-1}}$ is the electric permittivity of free space, and the density is given by $\rho_p=7,450\,\mathrm{kg\,m^{-3}}$. The top piezoelectric layer is therefore poled in the $+z$ direction, while the bottom piezoelectric layer is poled in the $-z$ direction (as in \autoref{fig:1c}). The thickness of each piezoelectric layer is taken to be $d_p=1.1\times10^{-4}\,\mathrm{m}$. 

As discussed by Wegert et al. \cite{Wegert_Wilks_Thamwattana_Challis_Koley_Meylan_2026}, the surface conductance $G$ is a tunable parameter in the model related to the resistivity of the powered device in the circuit. For the results presented here, we fix the ratio $G/C=1\,\mathrm{s}^{-1}$, where $C$ is the electrical surface capacitance given by the piezoelectric material. 

We take the number of computed dry modes for the plate to be 100 and the pixel size for the constant panel method to be $\Delta x=\Delta y=1/30$~m, resulting in $90^2$ cells for the $3$ m $\times$ $3$ m square plate.

\subsection{Different boundary conditions}
\label{sec: bcs}
We consider different boundary condition configurations for a square PWEC. Standard clamped (\autoref{eqn:clamped 3d}), simply supported (\autoref{eqn:simply-supported 3d}), and free (\autoref{eqn:free 3d}) edge conditions are considered, as well as one case of mixed boundary conditions in which only the left edge of the plate is clamped while the remaining edges are free. In all cases, an incident wave is considered in the $x$ direction ($\chi = 0$). 

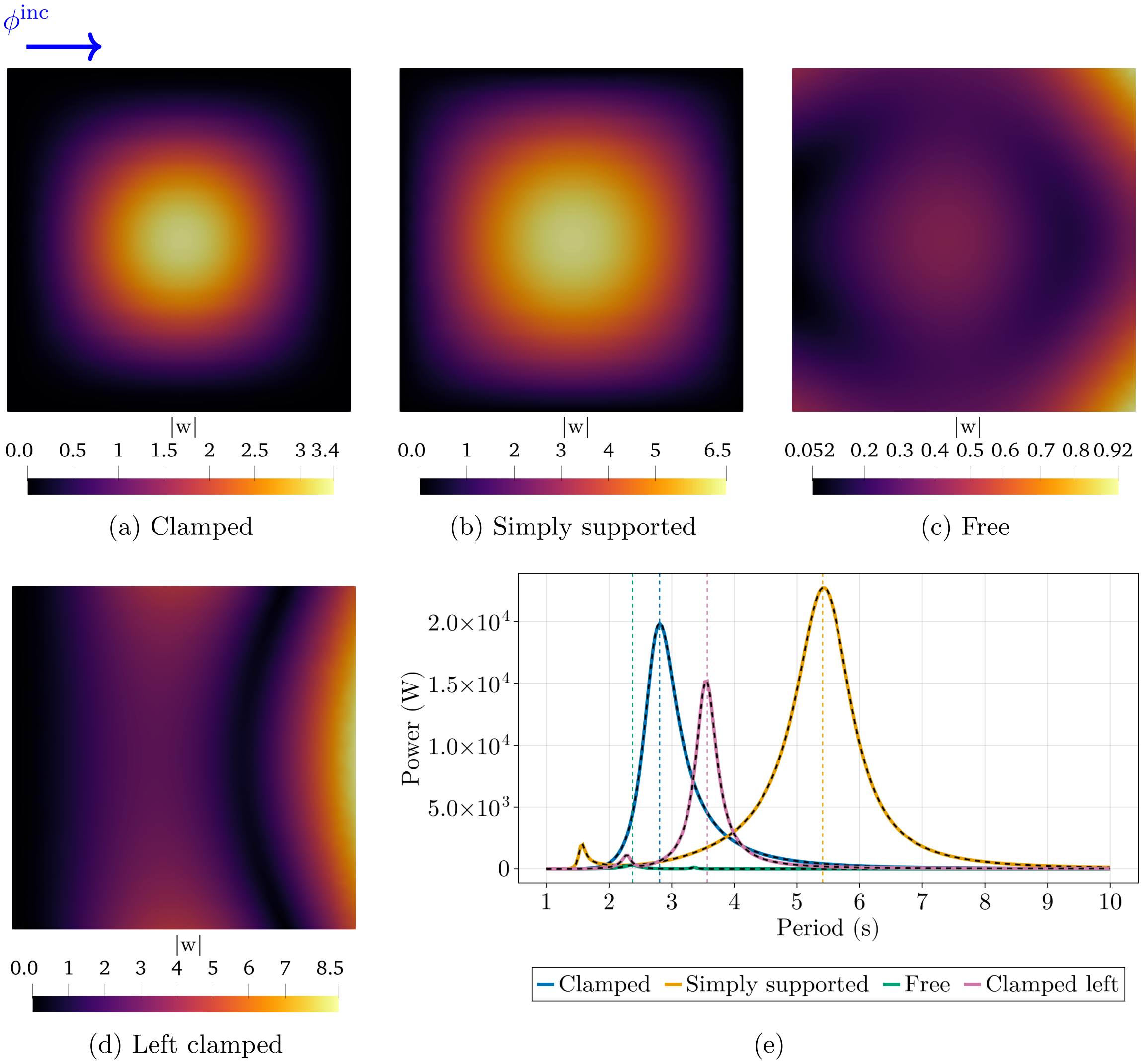
\begin{figure}
    \centering
    \begin{subfigure}{0.32\textwidth}
        \centering
        \begin{tikzpicture}
            \node[anchor=south west, inner sep=0] (img) at (0,0) {
              \includegraphics[width=\linewidth]{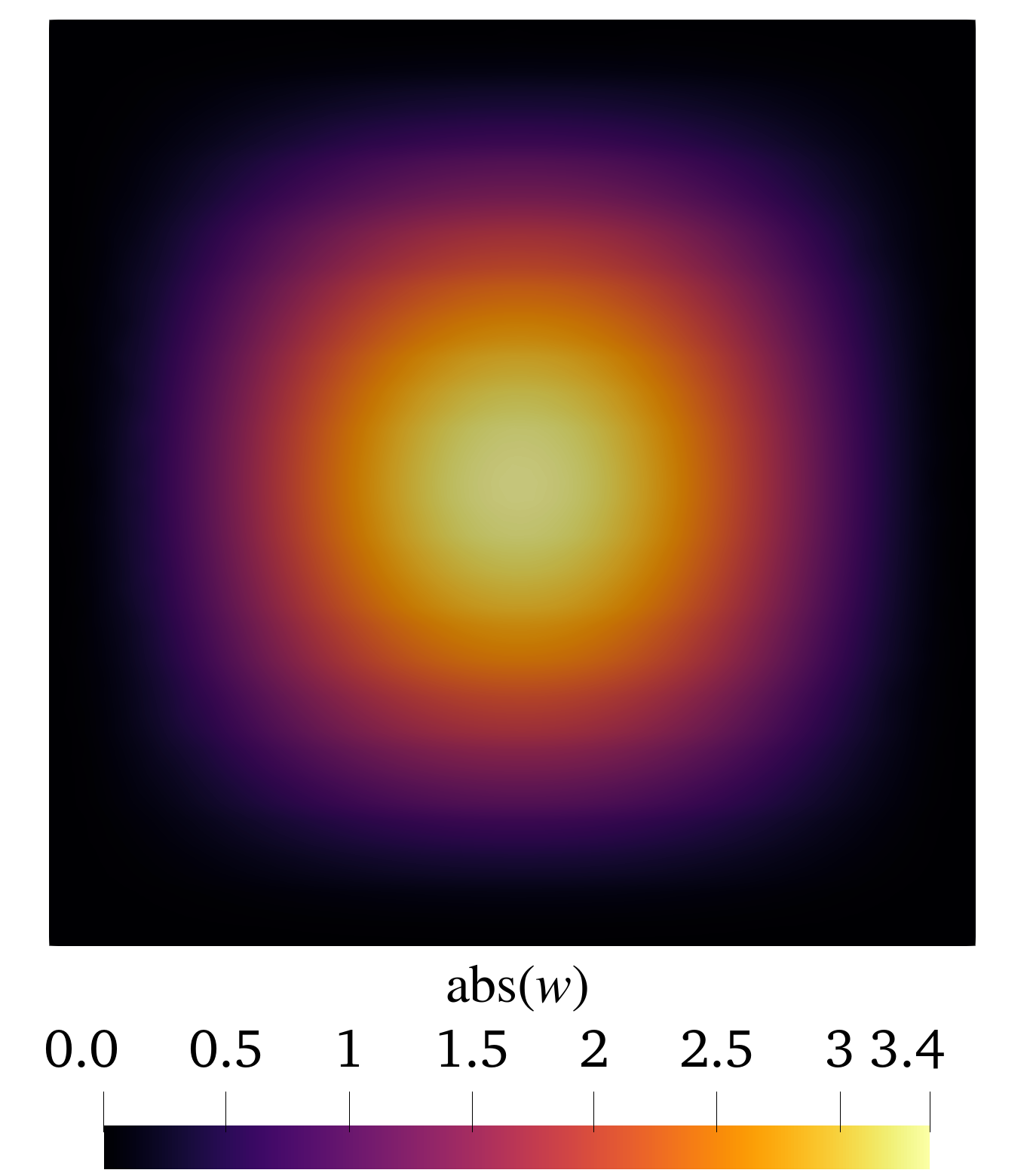}
            };
            \ifarxiv
            \draw[->, blue, ultra thick] (0.5, 6.0) node[above] {$\phi^{\rm inc}$} -- (1.5, 6.0);
            \else
            \draw[->, blue, ultra thick] (0.5, 5.2) node[above] {$\phi^{\rm inc}$} -- (1.5, 5.2);
            \fi

    \begin{scope}[x={(img.south east)}, y={(img.north west)}]
        \ifarxiv
        \node[
            fill=white,           
            text=black,           
            inner sep=0pt,        
            minimum width=2cm,  
            minimum height=0.1cm, 
            font=\scriptsize       
        ] at (0.42, 0.16) {$\qquad \quad |\w|$}; 
        \else
        \node[
            fill=white,           
            text=black,           
            inner sep=0pt,        
            minimum width=1.5cm,  
            minimum height=0.1cm, 
            font=\scriptsize       
        ] at (0.42, 0.16) {$\qquad \quad |\w|$}; 
        \fi
    \end{scope}
      \end{tikzpicture}
        \caption{Clamped}
    \end{subfigure}
    \begin{subfigure}{0.32\textwidth}
        \centering
        \begin{tikzpicture}
            \node[anchor=south west, inner sep=0] (img) at (0,0) {
                   \includegraphics[width=\linewidth]{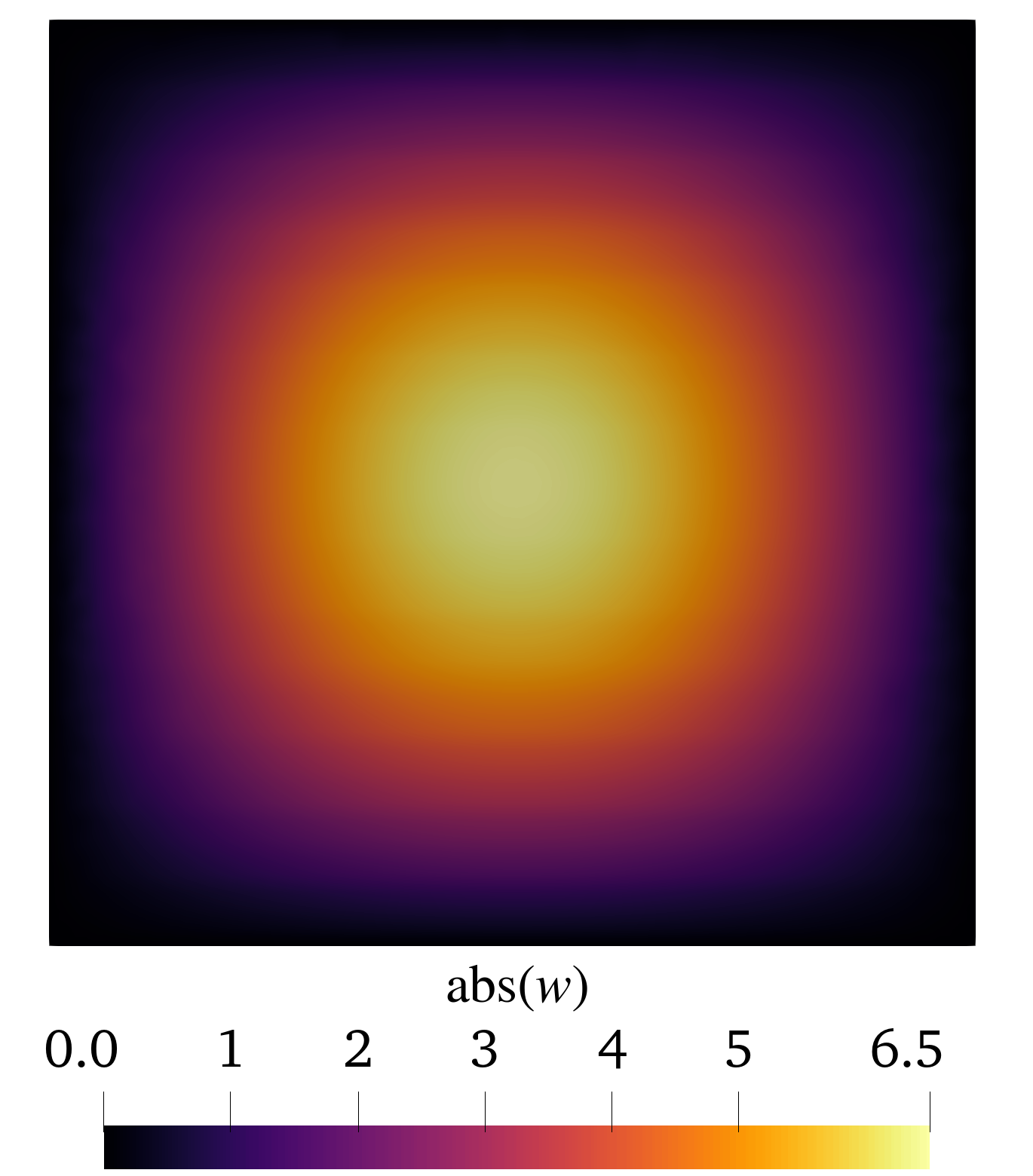}
                   };
    \begin{scope}[x={(img.south east)}, y={(img.north west)}]
        \ifarxiv
        \node[
            fill=white,           
            text=black,           
            inner sep=0pt,        
            minimum width=2cm,  
            minimum height=0.1cm, 
            font=\scriptsize       
        ] at (0.42, 0.16) {$\qquad \quad |\w|$}; 
        \else
        \node[
            fill=white,           
            text=black,           
            inner sep=0pt,        
            minimum width=1.5cm,  
            minimum height=0.1cm, 
            font=\scriptsize       
        ] at (0.42, 0.16) {$\qquad \quad |\w|$}; 
        \fi
    \end{scope}
      \end{tikzpicture}
        \caption{Simply supported}
    \end{subfigure}
    \begin{subfigure}{0.32\textwidth}
        \centering
        \begin{tikzpicture}
            \node[anchor=south west, inner sep=0] (img) at (0,0) {
        \includegraphics[width=\linewidth]{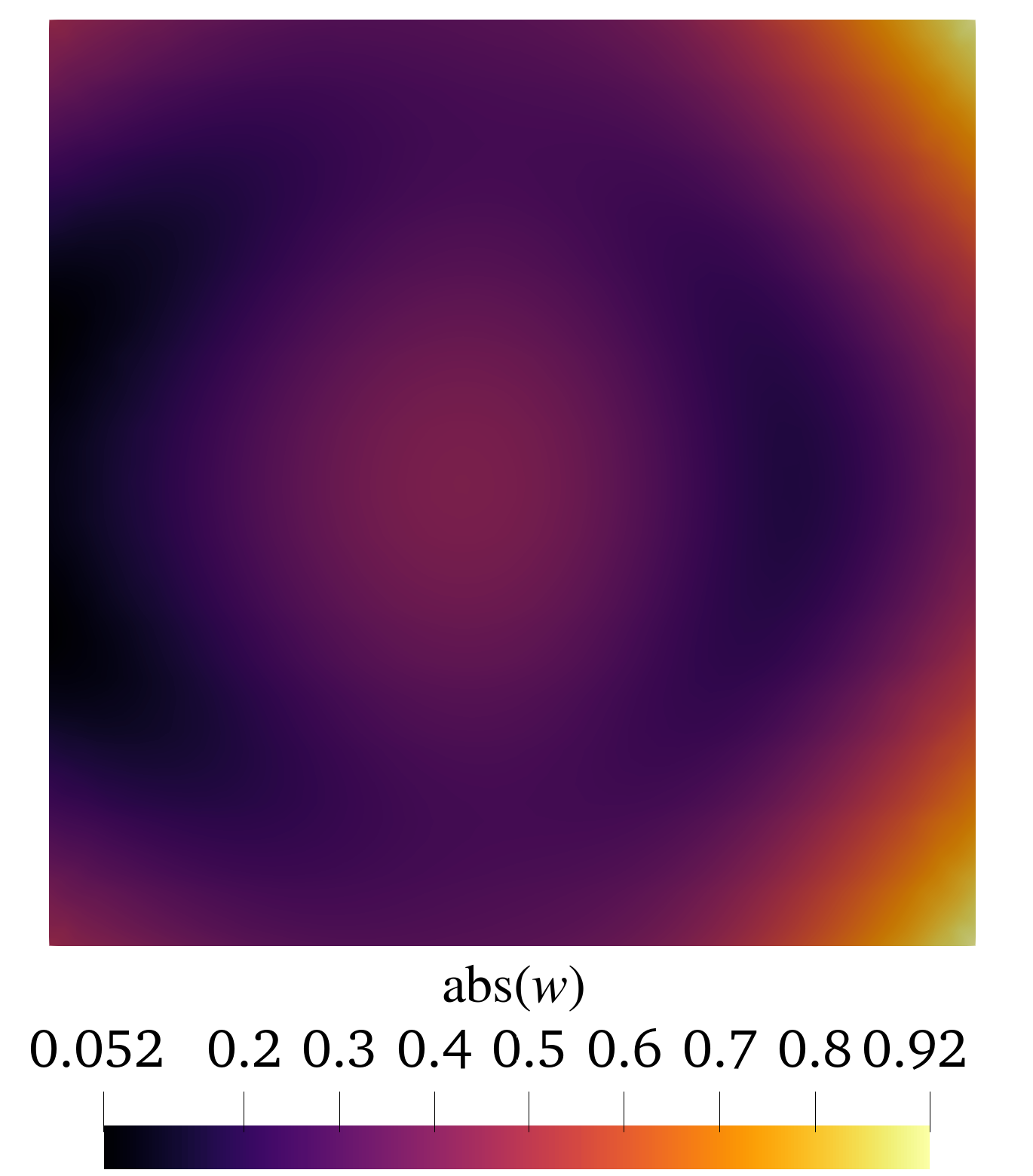}
        };
    \begin{scope}[x={(img.south east)}, y={(img.north west)}]
        \node[
            fill=white,           
            text=black,           
            inner sep=0pt,        
            minimum width=1.5cm,  
            minimum height=0.1cm, 
            font=\scriptsize       
        ] at (0.42, 0.16) {$\qquad \quad |\w|$}; 
    \end{scope}
      \end{tikzpicture}
        \caption{Free}
    \end{subfigure}
    \begin{subfigure}{0.32\textwidth}
        \centering
                \begin{tikzpicture}
            \node[anchor=south west, inner sep=0] (img) at (0,0) {
            \includegraphics[width=\linewidth]{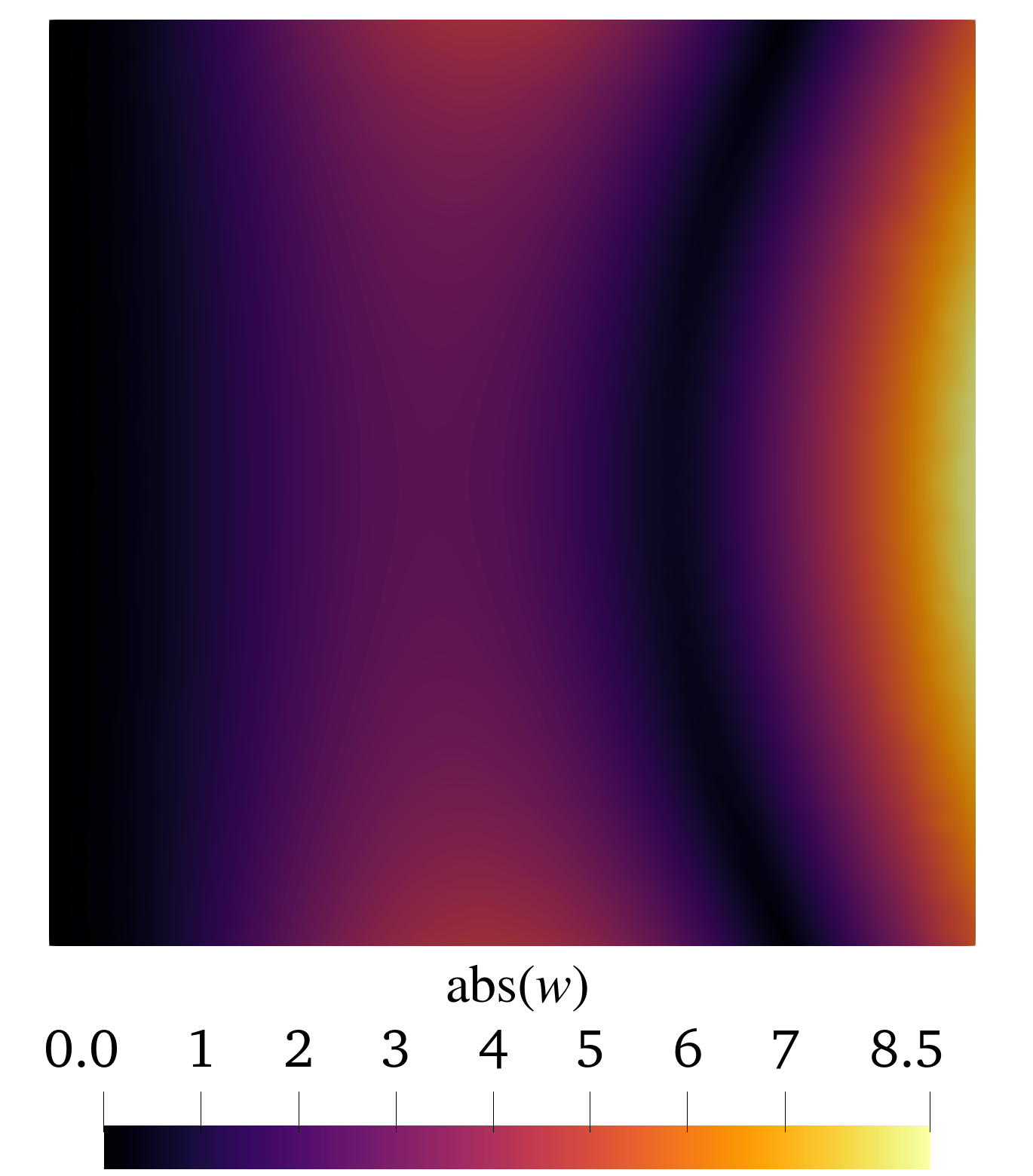}
        };
    \begin{scope}[x={(img.south east)}, y={(img.north west)}]
        \ifarxiv
        \node[
            fill=white,           
            text=black,           
            inner sep=0pt,        
            minimum width=2cm,  
            minimum height=0.1cm, 
            font=\scriptsize       
        ] at (0.42, 0.16) {$\qquad \quad |\w|$}; 
        \else
        \node[
            fill=white,           
            text=black,           
            inner sep=0pt,        
            minimum width=1.5cm,  
            minimum height=0.1cm, 
            font=\scriptsize       
        ] at (0.42, 0.16) {$\qquad \quad |\w|$}; 
        \fi
    \end{scope}
      \end{tikzpicture}
        \caption{Left clamped}
    \end{subfigure}
    \begin{subfigure}{0.64\textwidth}
        \centering
        \includegraphics[width=\linewidth]{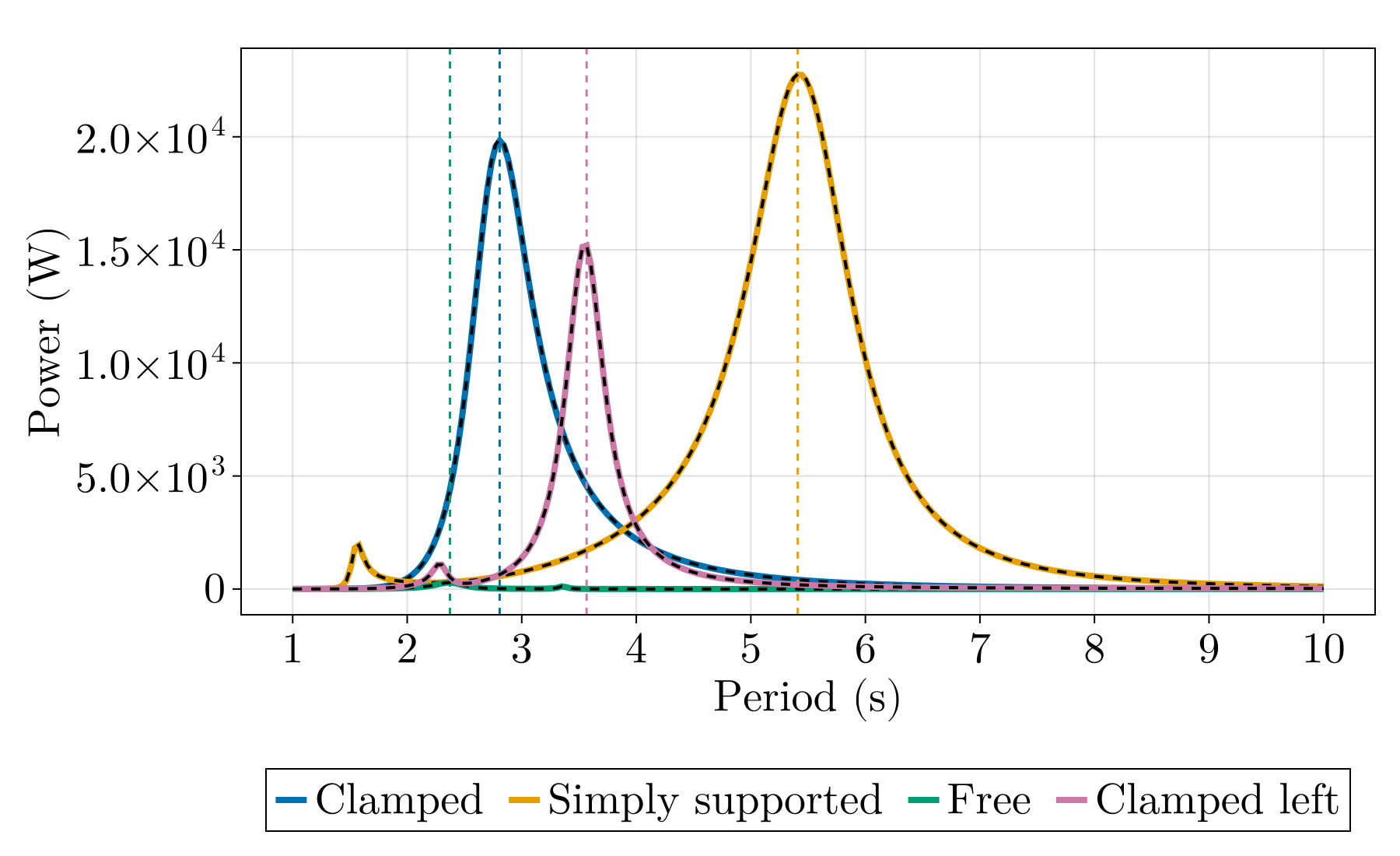}
        \caption{}
    \end{subfigure}
    \caption{(a)--(d) The computed displacement of a submerged square PWEC under different boundary conditions when the incident wave is oriented in the $x$ direction (indicated by the blue arrow). (e) The near-field power (solid coloured curves) and far-field power (black dashed curves) generated at different incident wave periods for the considered boundary conditions. For each of (a)--(d) the plate displacement is visualised at the wave period corresponding to the maximum power indicated by the vertical dashed lines in (e).}
    \label{fig:bcs}
\end{figure}

\autoref{fig:bcs} shows the power generated for different incident wave periods for each set of boundary conditions, as well as the plate displacement for each case corresponding to the wave period that generates maximum power. To validate that the numerical method adheres to energy balance, the power is computed in both the near field (\autoref{eqn: nearfield}) and far field (\autoref{eqn: farfield}), and the two computations agree in all cases. The results show that the simply supported, clamped, and left-clamped PWECs offer the largest power generation, while the free PWEC yields relatively small power generation. Although the left-clamped PWEC yields slightly less power generation than the clamped or simply supported PWECs, it is likely more realistic from an engineering point of view because only a single edge is constrained. We remark that other types of boundary conditions (e.g., mooring conditions) should be considered in future; however, these are outside the scope of this manuscript.

\subsection{Varying the incident wave angle}
\label{sec: chi}
We next consider varying the angle of the incident wave and compute the power generated by a square left-clamped PWEC (case (d) in \autoref{fig:bcs}). Since PZT-5H is transversely isotropic, the effect of a change in the incident wave angle will be purely geometric, resulting from the shape of the plate and the mixed boundary conditions. 

\begin{figure}
    \centering
    \begin{subfigure}{1\textwidth}
        \centering
        \begin{tikzpicture}
            \node[anchor=west, inner sep=0] (img) at (0,0) {
      \includegraphics[width=0.3\linewidth]{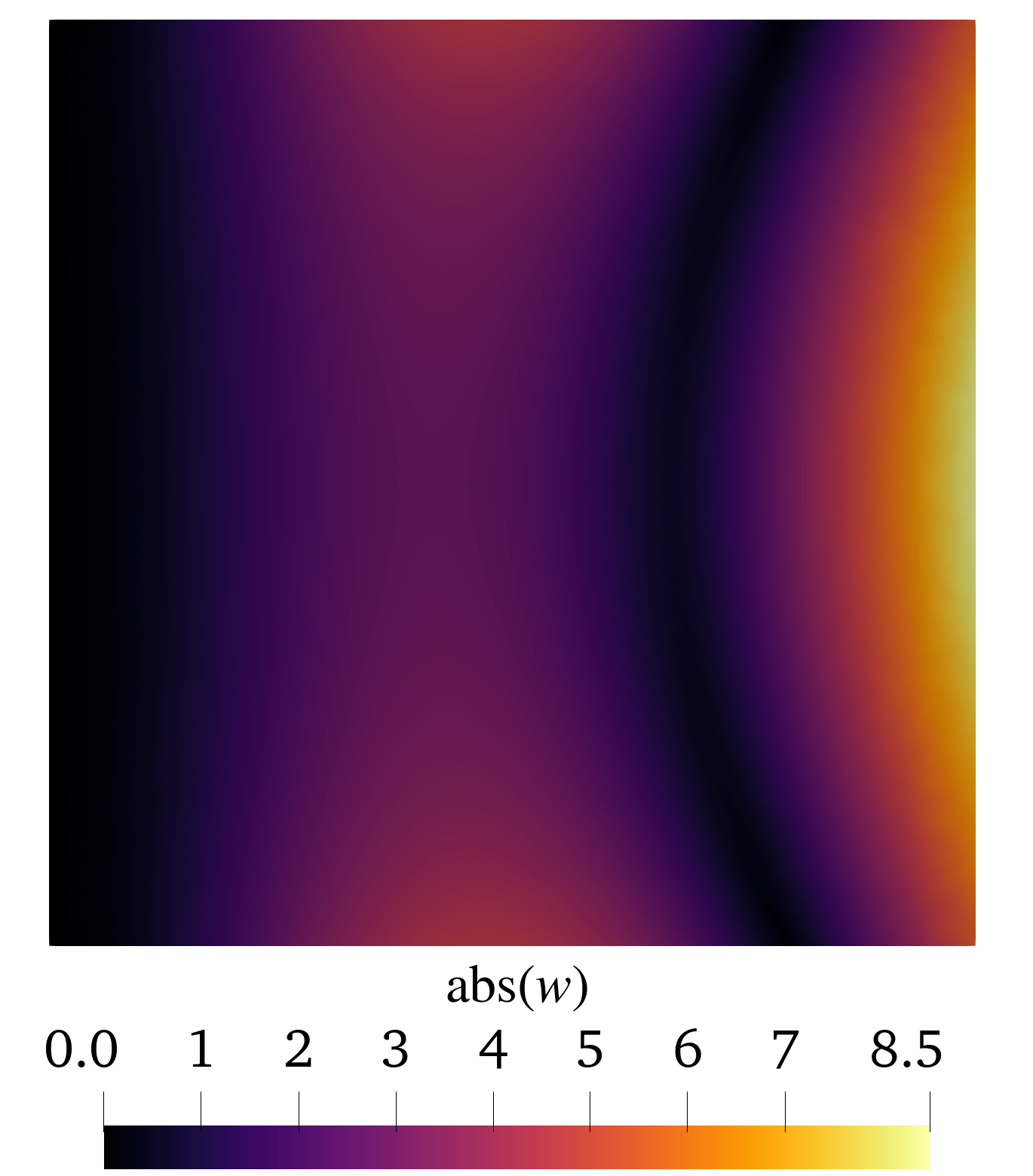}
        \includegraphics[width=0.3\linewidth]{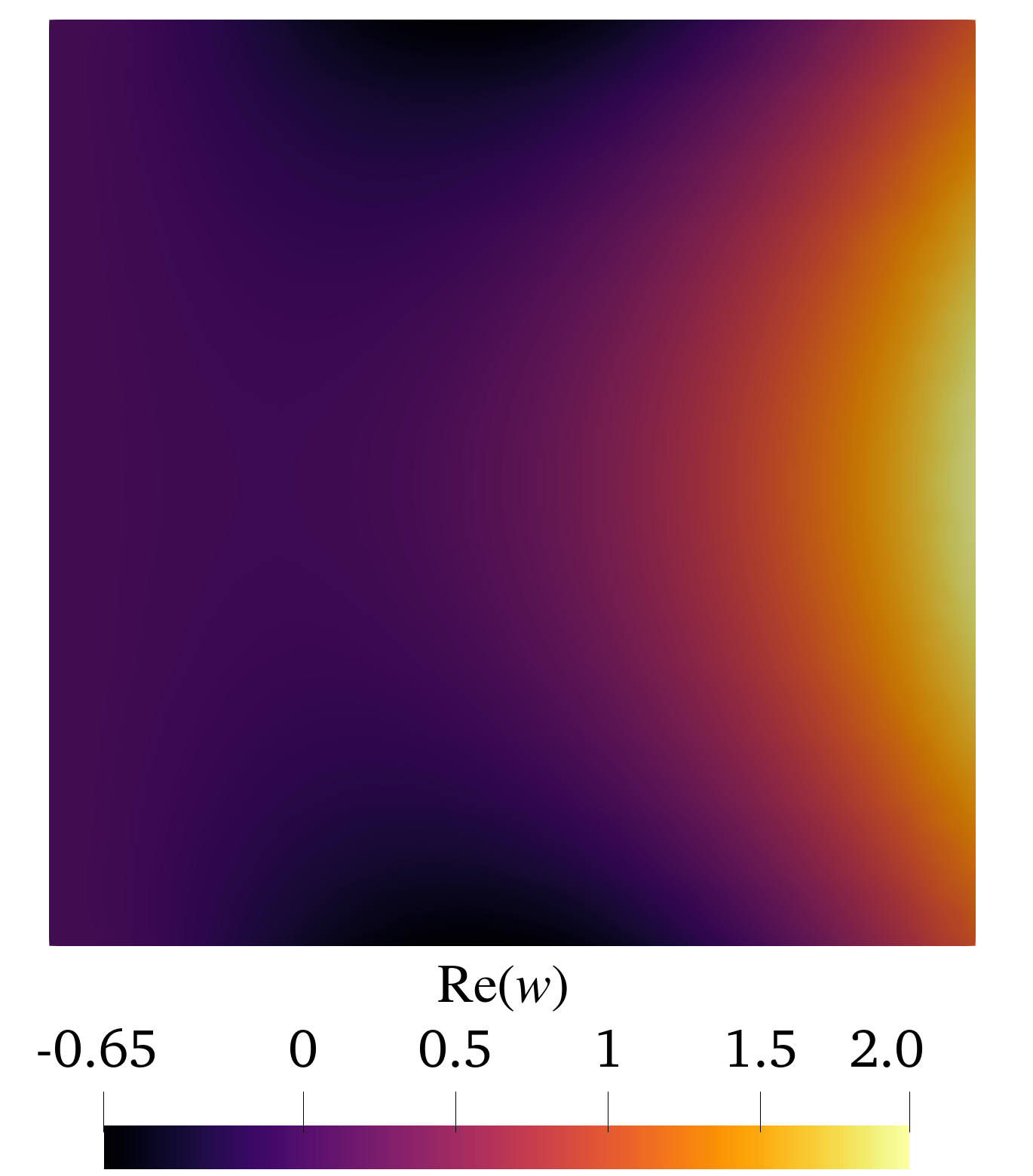}
        \includegraphics[width=0.3\linewidth]{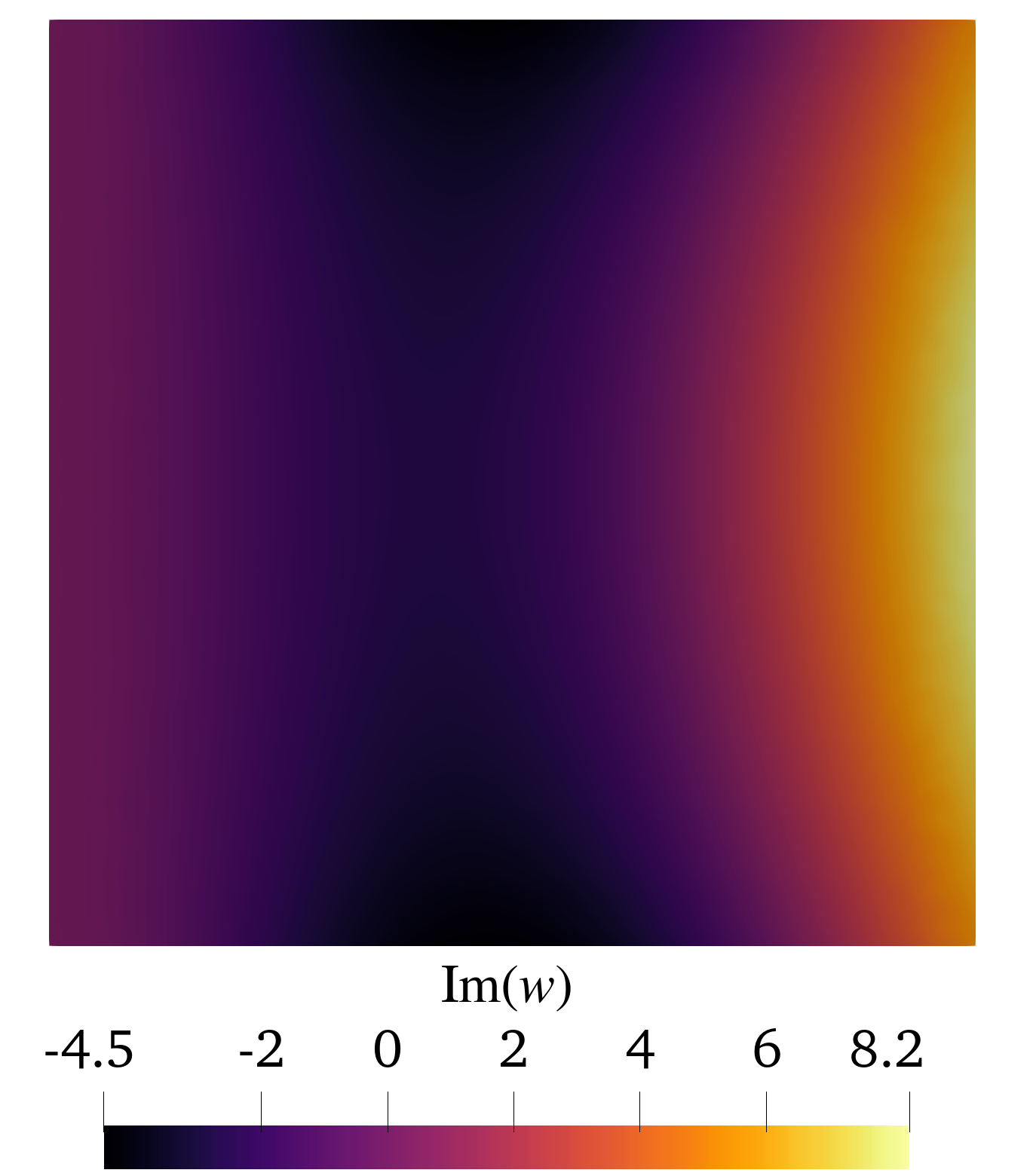}
            };
        
            \draw[->, blue, ultra thick] (-0.6, 0.3) node[below] {$\phi^{\rm inc}$} -- (0, 0.3);

    \begin{scope}[x={(img.south east)}, y={(img.north west)}]
        \node[
            fill=white,           
            text=black,           
            inner sep=0pt,        
            minimum width=1.5cm,  
            minimum height=0.1cm, 
            font=\scriptsize       
        ] at (0.14, -0.54) {$\qquad |\w|$};

\node[
            fill=white,           
            text=black,           
            inner sep=0pt,        
            minimum width=1.5cm,  
            minimum height=0.1cm, 
            font=\scriptsize       
        ] at (0.47, -0.21) {$\qquad \mathrm{Re}(\w)$}; 

        \node[
            fill=white,           
            text=black,           
            inner sep=0pt,        
            minimum width=1.5cm,  
            minimum height=0.1cm, 
            font=\scriptsize       
        ] at (0.82, 0.145) {$\qquad \mathrm{Im}(\w)$}; 
        
    \end{scope}
      \end{tikzpicture}
        \caption{$\chi=0$}
    \end{subfigure}
    \begin{subfigure}{1\textwidth}
        \centering
                \begin{tikzpicture}
            \node[anchor=west, inner sep=0] (img) at (0,0) {
        \includegraphics[width=0.3\linewidth]{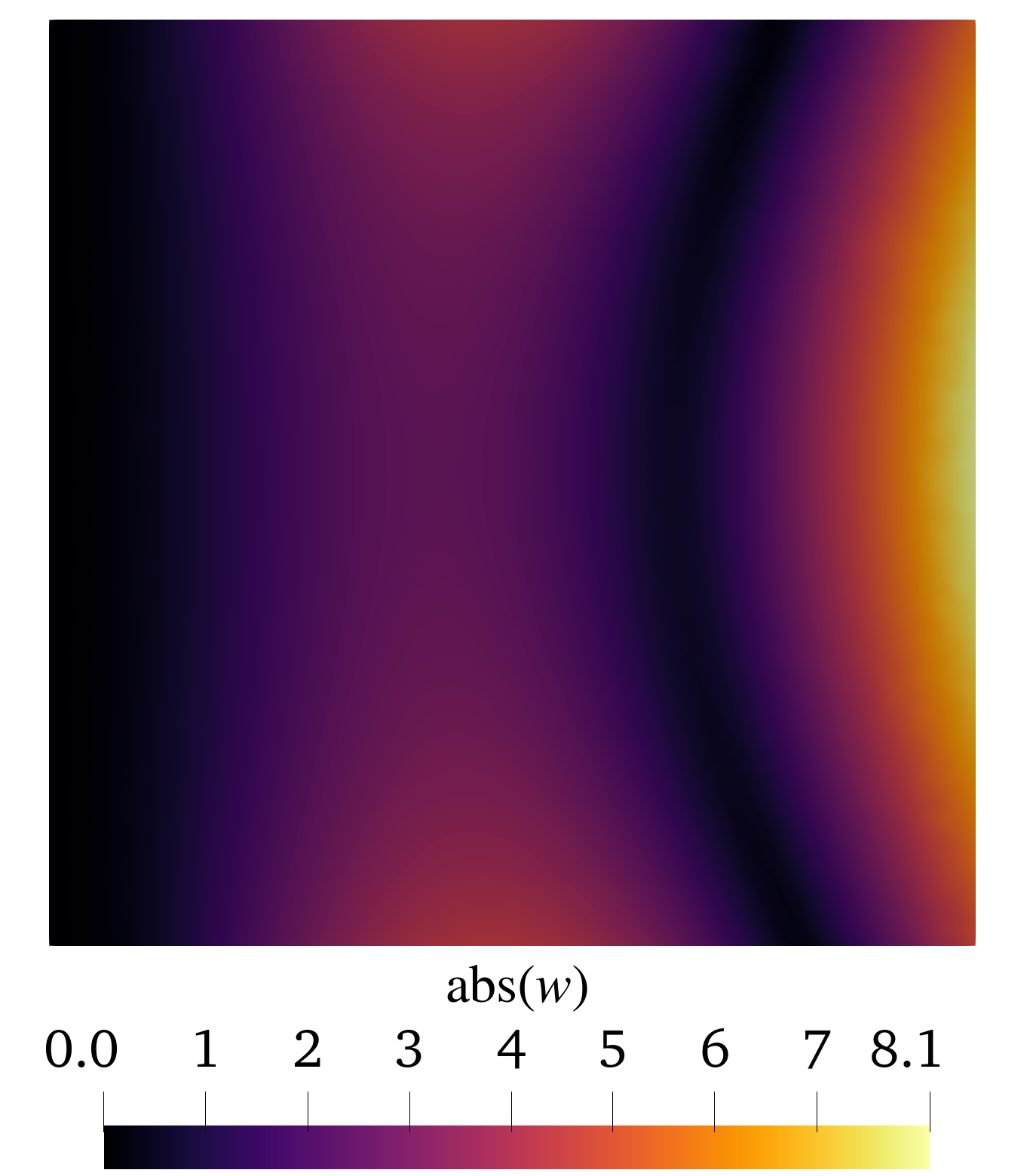}
        \includegraphics[width=0.3\linewidth]{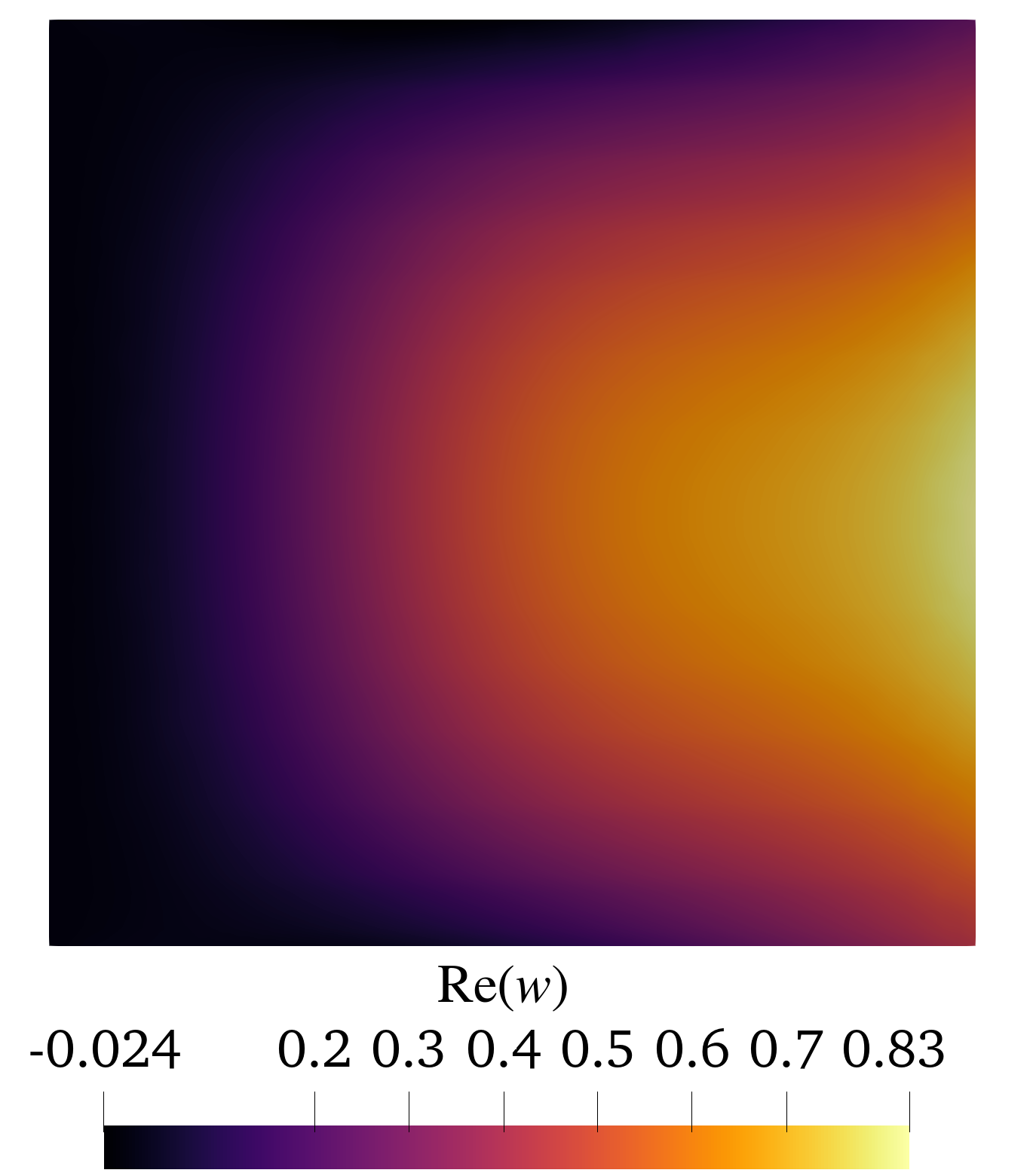}
        \includegraphics[width=0.3\linewidth]{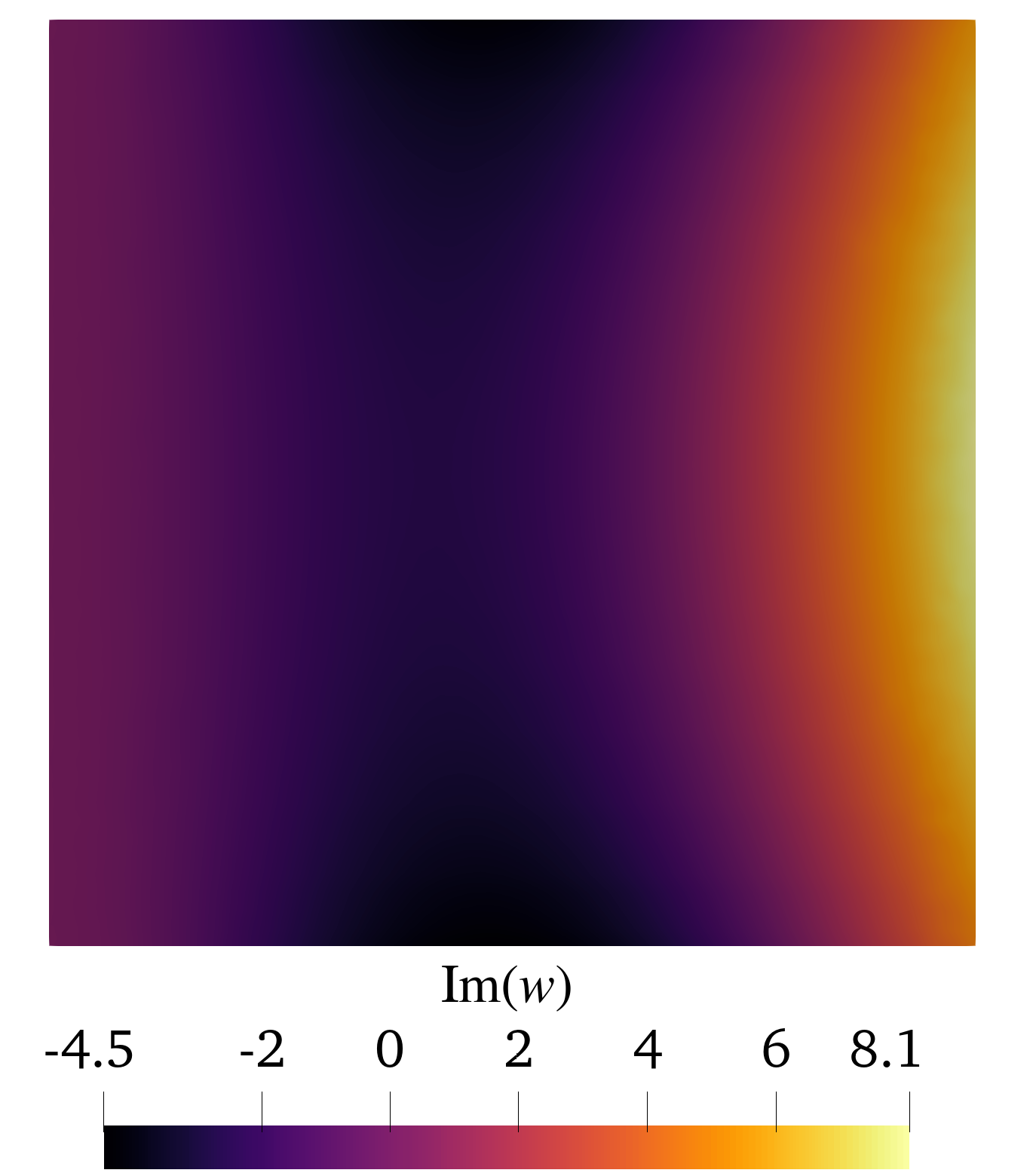}
            };

        \draw[->, blue, ultra thick] (-0.6, 0.3) node[below] {$\phi^{\rm inc}$} -- (-0.17573593128807147,0.7242640687119284);
            \begin{scope}[x={(img.south east)}, y={(img.north west)}]
        \node[
            fill=white,           
            text=black,           
            inner sep=0pt,        
            minimum width=1.5cm,  
            minimum height=0.1cm, 
            font=\scriptsize       
        ] at (0.14, -0.54) {$\qquad |\w|$};

\node[
            fill=white,           
            text=black,           
            inner sep=0pt,        
            minimum width=1.5cm,  
            minimum height=0.1cm, 
            font=\scriptsize       
        ] at (0.47, -0.21) {$\qquad \mathrm{Re}(\w)$}; 

        \node[
            fill=white,           
            text=black,           
            inner sep=0pt,        
            minimum width=1.5cm,  
            minimum height=0.1cm, 
            font=\scriptsize       
        ] at (0.82, 0.145) {$\qquad \mathrm{Im}(\w)$}; 
        
    \end{scope}
      \end{tikzpicture}
        \caption{$\chi=\pi/4$}
    \end{subfigure}
    \begin{subfigure}{1\textwidth}
        \centering
                \begin{tikzpicture}
            \node[anchor=west, inner sep=0] (img) at (0,0) {
        \includegraphics[width=0.3\linewidth]{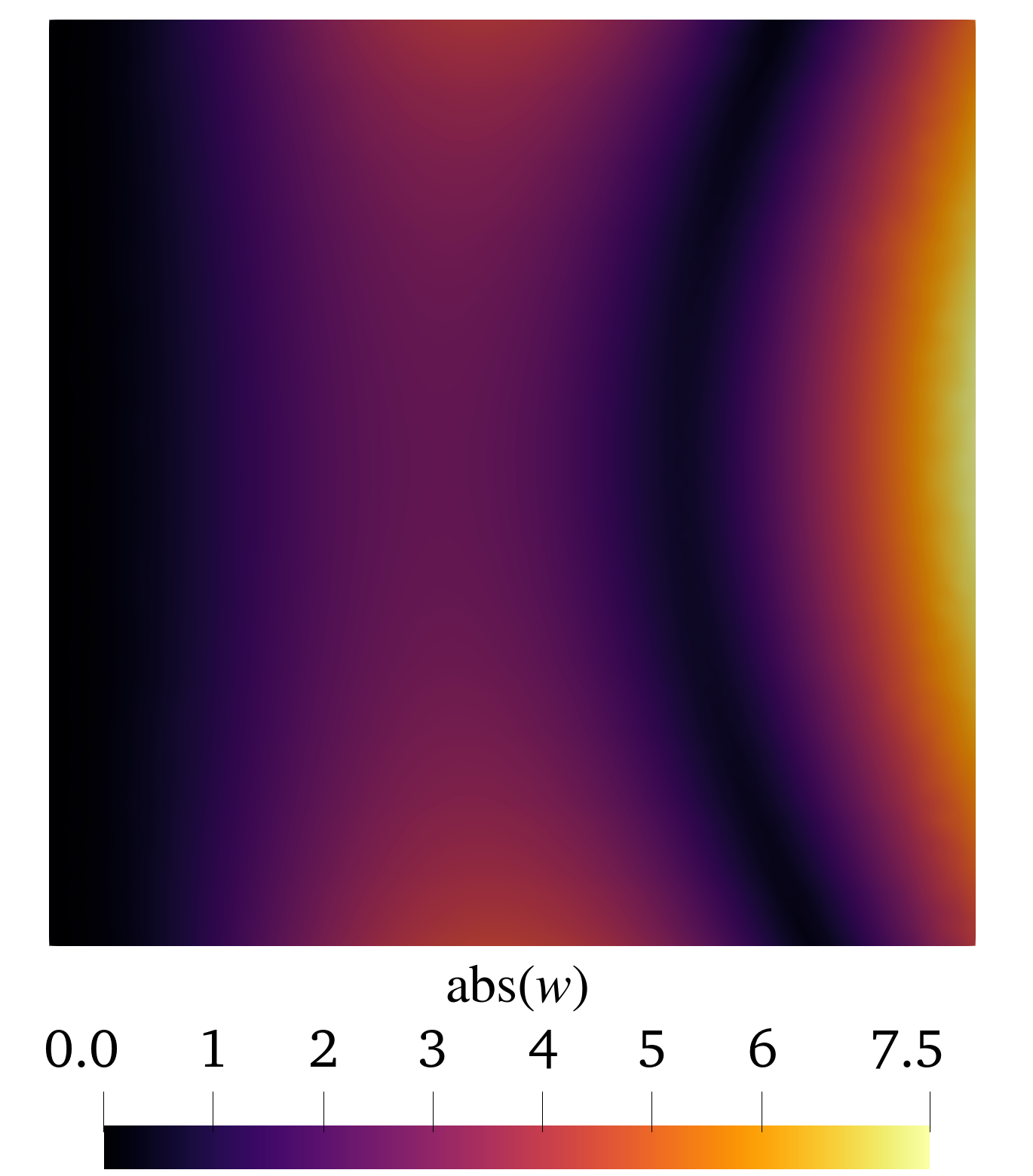}
        \includegraphics[width=0.3\linewidth]{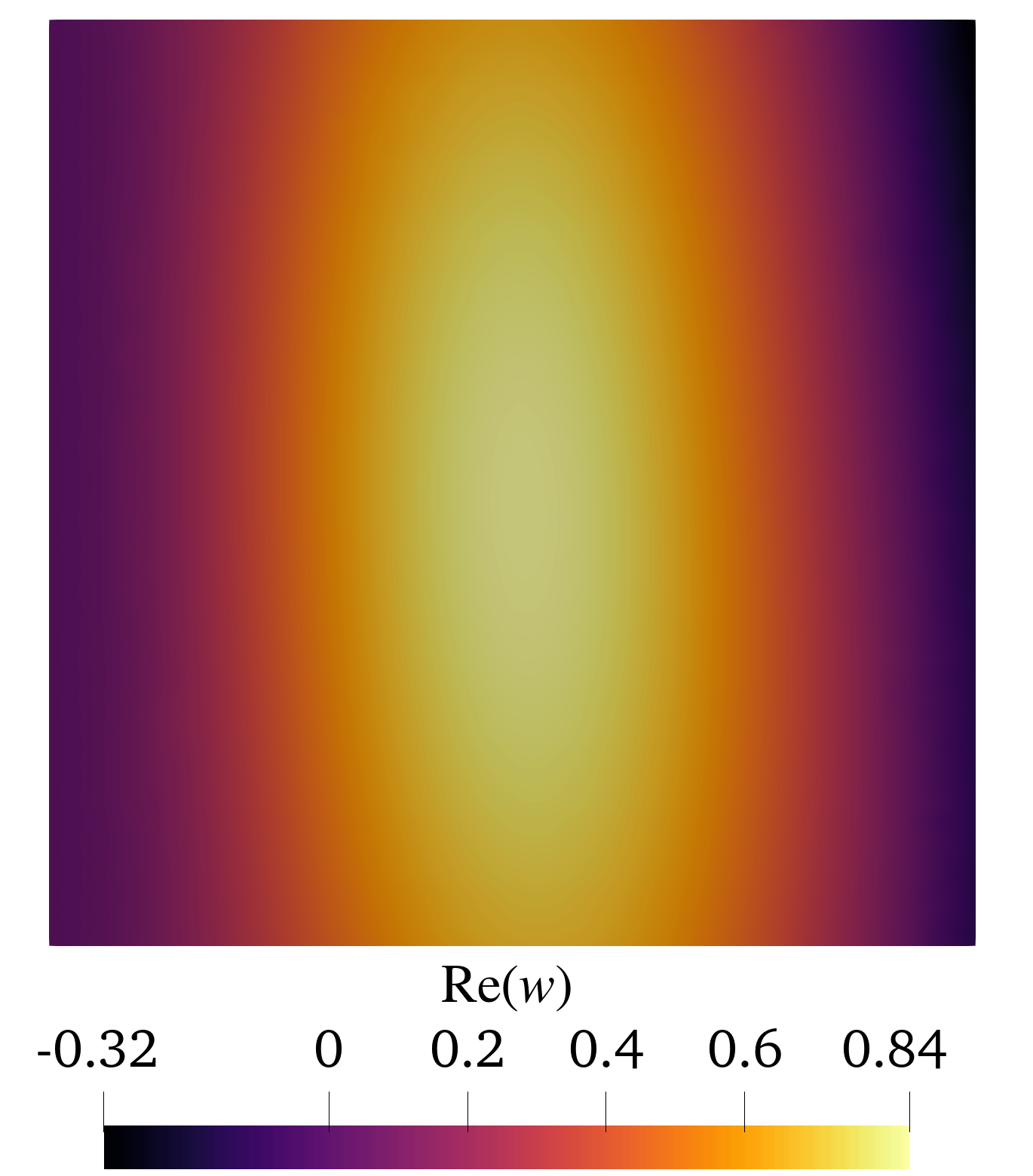}
        \includegraphics[width=0.3\linewidth]{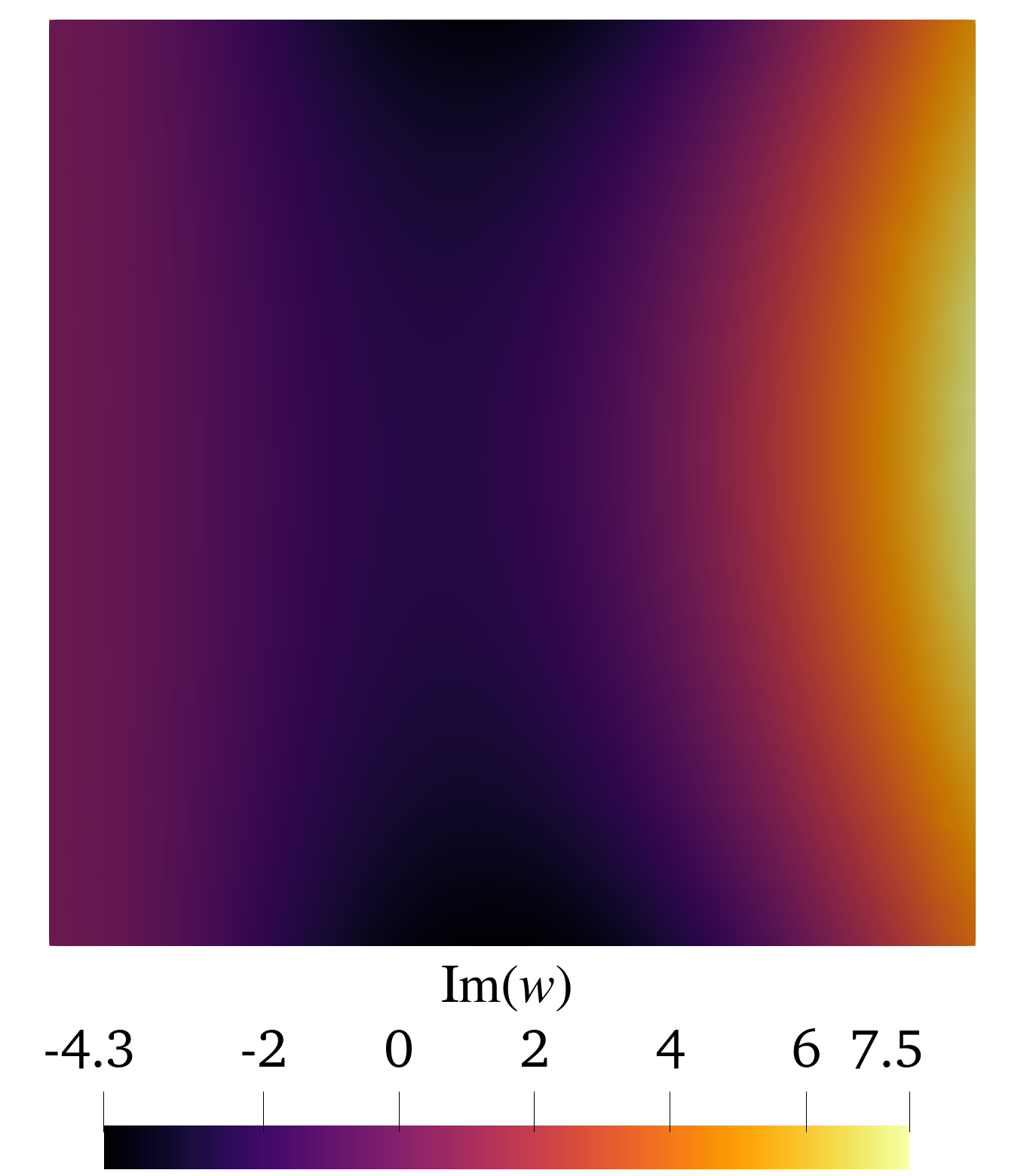}
            };
        
            \draw[->, blue, ultra thick] (-0.6, 0.3) node[below] {$\phi^{\rm inc}$} -- (-0.6, 0.9);

                \begin{scope}[x={(img.south east)}, y={(img.north west)}]
        \node[
            fill=white,           
            text=black,           
            inner sep=0pt,        
            minimum width=1.5cm,  
            minimum height=0.1cm, 
            font=\scriptsize       
        ] at (0.14, -0.54) {$\qquad |\w|$};

\node[
            fill=white,           
            text=black,           
            inner sep=0pt,        
            minimum width=1.5cm,  
            minimum height=0.1cm, 
            font=\scriptsize       
        ] at (0.47, -0.21) {$\qquad \mathrm{Re}(\w)$}; 

        \node[
            fill=white,           
            text=black,           
            inner sep=0pt,        
            minimum width=1.5cm,  
            minimum height=0.1cm, 
            font=\scriptsize       
        ] at (0.82, 0.145) {$\qquad \mathrm{Im}(\w)$}; 
        
    \end{scope}
      \end{tikzpicture}
        \caption{$\chi=\pi/2$}
    \end{subfigure}
    \includegraphics[width=0.75\linewidth]{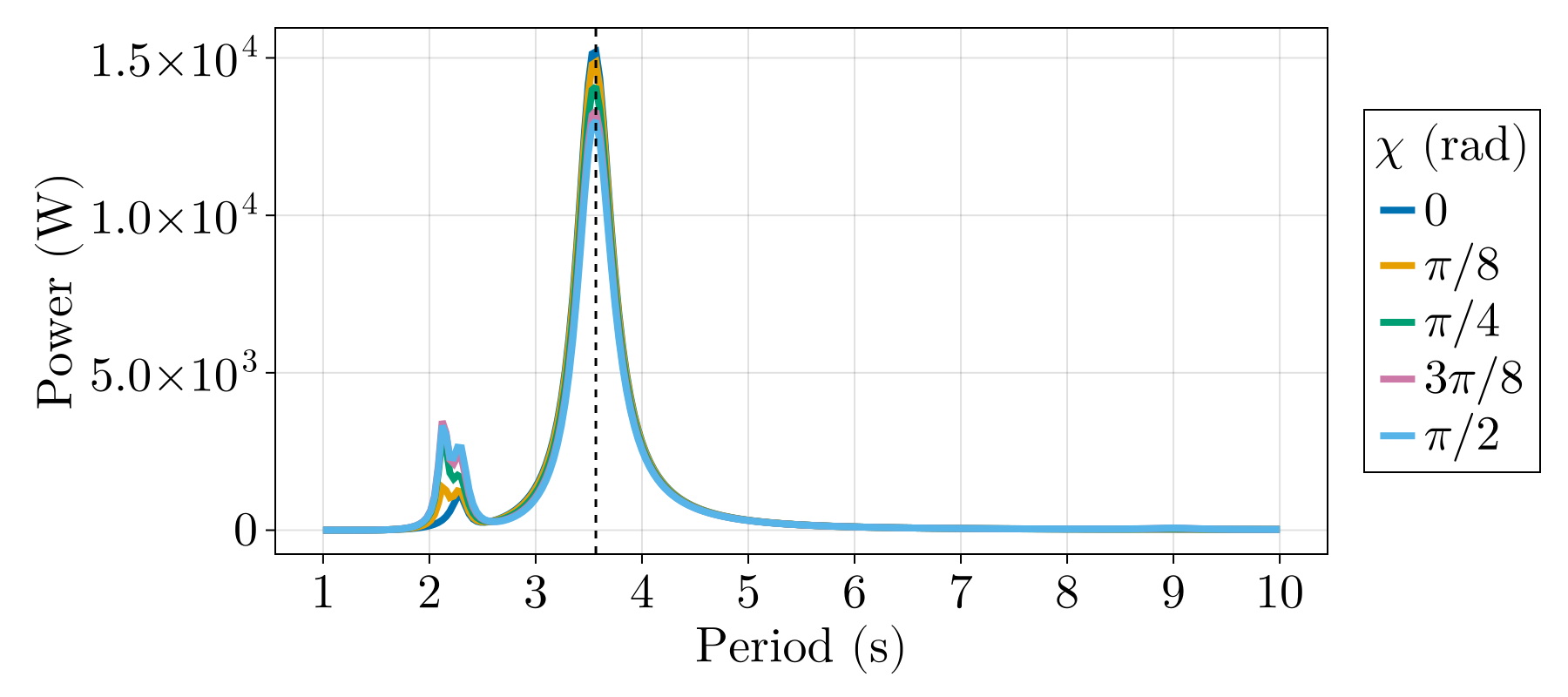}
    \caption{(a)--(c) The computed displacement of a left-clamped submerged square PWEC at the wave period that generates maximum power for different angles of the incident wave. d) The power generated by a left-clamped submerged square PWEC for different incident wave angles and periods. }
    \label{fig:incident angle}
\end{figure}
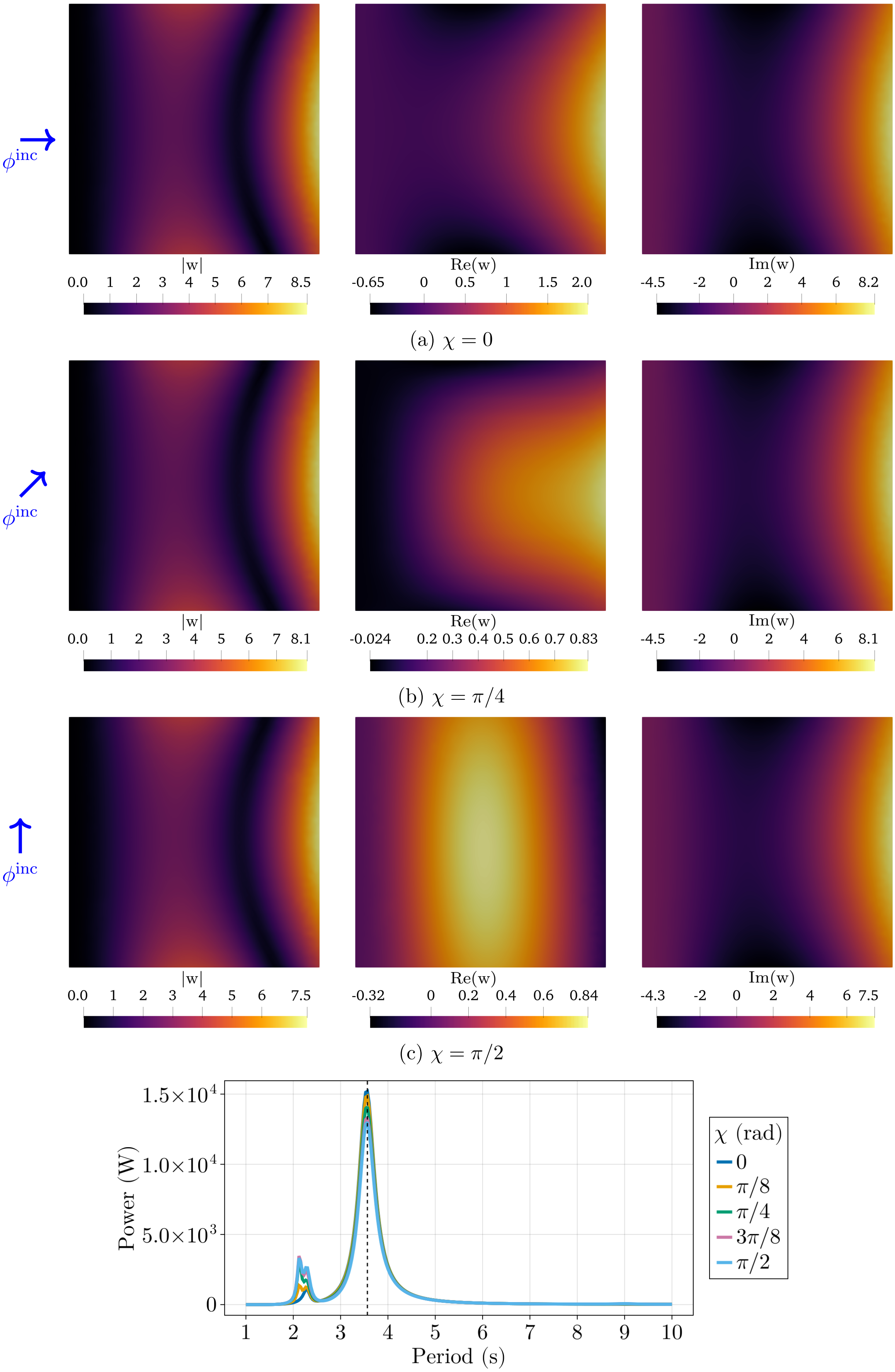

\autoref{fig:incident angle} shows the power generated for different incident wave angles between $0$ and $\pi/2$, as well as the plate displacement at different incident wave angles corresponding to the wave period that generates the maximum power. The results show that as the incident wave angle changes from $0$ to $\pi/2$, the maximum power decreases slightly. Also, the magnitude of the plate displacement decreases at the wave period that gives maximum power ($T\approx3.6$\,s). Near the other peak in power generation ($T\approx2.2$\,s), the opposite phenomenon is observed, i.e., the power increases as the incident wave angle increases from $0$ to $\pi/2$.

Overall, these results demonstrate that the effect of the incident wave angle on power generation is relatively small. We expect that for piezoelectric materials that are strongly anisotropic, the effect will be more significant. The open-source computational tools made available with this paper will enable researchers to further investigate this aspect of PWEC design. 

\section{Shape optimisation}\label{sec: shape_optim}
In this section, a preliminary investigation of PDE-constrained shape optimisation for PWECs is presented.
\subsection{Approach}
 We consider the problem of maximising the power generated per unit area of the PWEC for a given incident wave period. Generally, this can be written as
\begin{equation}\label{optim problem general}
    \max_{\Gamma\in \mathcal{W}} \frac{\mathcal{P}_{\rm nf}(\Gamma,\w(\Gamma,T))}{|\Gamma|},
\end{equation}
where $\mathcal{W}$ is the set of admissible plate geometries, $\w(\Gamma,T)$ is the solution of \autoref{eqn: the model} on $\Gamma$ at wave period $T=2\pi/\omega$, $\mathcal{P}_{\rm nf}(\Gamma,\w(\Gamma,T))$ is the corresponding generated power, and $|\Gamma|$ is the area of the plate. Gradient-based shape and topology optimisation techniques (e.g., \cite{Allaire_Dapogny_Jouve_2021}) could be used to solve \autoref{optim problem general}. However, this requires significant further investigation that is outside the scope of this manuscript. We will instead consider a simplified version of \autoref{optim problem general} with the aim of investigating the question: \textit{can shape optimisation yield meaningfully improved PWEC designs?}.

To simplify \autoref{optim problem general}, we take inspiration from Ganesh et al. \cite{Ganesh_Hawkins_Kordzakhia_Unicomb_2022} and consider geometries $\Gamma_{\boldsymbol{a}}$ parameterised by $\boldsymbol{X}(r,\theta;\boldsymbol{a})=(r\cos(\theta),r\sin(\theta))$ for $\theta\in[0,2\pi)$ and $0<r\leq r(\theta;\boldsymbol{a})$ where $r(\theta;\boldsymbol{a})$ is given by
\begin{equation}\label{eqn: radius}
    r(\theta;\boldsymbol{a})=\exp\left({\sum_{j=0}^{n-1}a_j\cos(j\theta)}\right).
\end{equation}
Here, $\boldsymbol{a}=(a_0,\dots,a_{n-1})\in\mathbb{R}^{n}$ are the series coefficients. The feasible set of geometries $\mathcal{W}_n\subset\mathcal{W}$ thus consists of symmetric star-shaped PWECs with regularity given by $n$. Note that the choice of \autoref{eqn: radius} ensures that the boundaries of the plate $\partial\Gamma$ do not self-intersect. 

Using this parametrisation of the geometries, \autoref{optim problem general} becomes
\begin{equation}
    \label{eqn: power functional}
    \max_{\boldsymbol{a}\in\mathbb{R}^{n}}\frac{\mathcal{P}_{\rm nf}(\Gamma_{\boldsymbol{a}},\w(\Gamma_{\boldsymbol{a}},T))}{|\Gamma_{\boldsymbol{a}}|}.
\end{equation}
Because of the choice of parametrisation, the number of optimisation variables is very small relative to typical shape optimisation problems. We can therefore employ derivative-free optimisation techniques in order to find PWEC designs that improve the objective functional.

To construct $\Gamma_{\boldsymbol{a}}$ for a given $\boldsymbol{a}$, we construct body-fitted meshes using Gmsh \cite{10.1002/nme.2579} and solve for $\w(\Gamma_{\boldsymbol{a}},T)$ in \autoref{eqn: the model} using the approach described above (\autoref{sec:methods}). The meshes are generated by discretising the boundary described by $\boldsymbol{X}$ on $r=r(\theta;\boldsymbol{a})$ with 200 arc-length-spaced line segments. We apply clamped boundary conditions on the line segments that lie at angles from $\theta=11\pi/12$ to $\theta=13\pi/12$, while the remaining boundaries are taken as free. Finally, we take the incident wave to be in the $x$ direction. 

For the optimisation algorithm we use the Evolutionary Centers Algorithm (ECA) \cite{Mejia-de-Dios2019} provided in the Julia package Metaheuristics.jl \cite{metaheuristics2022}. This algorithm has the benefit of being derivative-free, making the implementation straightforward but more expensive because the objective, and hence the hydroelectromechanical model, needs to be evaluated many times. The optimisation algorithm is non-deterministic, and we therefore use the seed ``2026'' for the purpose of reproducibility. The PDE-constrained optimisation problem is likely non-convex, and thus it is difficult to find good local maxima. Since our goal is to find PWEC designs that improve the objective, rather than finding a local maximum, we cap the maximum number of outer iterations of ECA to 60. 

\subsection{PWECs optimised for a single wave period}
\autoref{fig:shape opt, T=4,4.5,5} shows PWEC shape optimisation results for incident wave periods of $T=4,$ $4.5$ and $5$ seconds with $n=6$ series coefficients parametrising the shape. These wave periods translate to wave frequencies of $\omega = 2\pi /4, 2\pi/4.5$ and $2\pi/5$ s$^{-1}$. For comparison purposes we include a square reference PWEC that has the same area as the PWEC optimised for $T=5$~s. \autoref{fig:shape opt, n=4,5,6} shows PWEC shape optimisation results with $n=4$, 5 and 6 series coefficients parametrising the shape and a fixed incident wave period of $T=5$ s. The values of the series coefficients $\boldsymbol{a}$ that generate the PWECs in \autoref{fig:shape opt, T=4,4.5,5} and \autoref{fig:shape opt, n=4,5,6} are given in Table~\ref{tab:shape opt, T=4,4.5,5} and Table~\ref{tab:shape opt, n=4,5,6}, respectively. 

Looking closely at \autoref{fig:power, n=4,5,6}, we see that the PWEC optimised with 5 series coefficients out-performs the PWEC optimised with 6 series coefficients. The inferiority of the design with more series coefficients is proof that, as expected, the shape optimisation results are not optimal. Nevertheless, the results in both \autoref{fig:shape opt, T=4,4.5,5} and \autoref{fig:shape opt, n=4,5,6} demonstrate a significant improvement in power generation at the optimised wave period compared to the reference PWEC. 

\begin{figure}
    \centering
    \begin{tikzpicture}[overlay]        
    \draw[->, blue, ultra thick] (-0.1, 2.2) node[left] {$\phi^{\rm inc}$} -- (-0.1, 3.2);
    \end{tikzpicture}
\begin{subfigure}{0.32\textwidth}
    \centering
    \begin{tikzpicture}
            \node[anchor=south west, inner sep=0] (img) at (0,0) {
    \includegraphics[width=\linewidth]{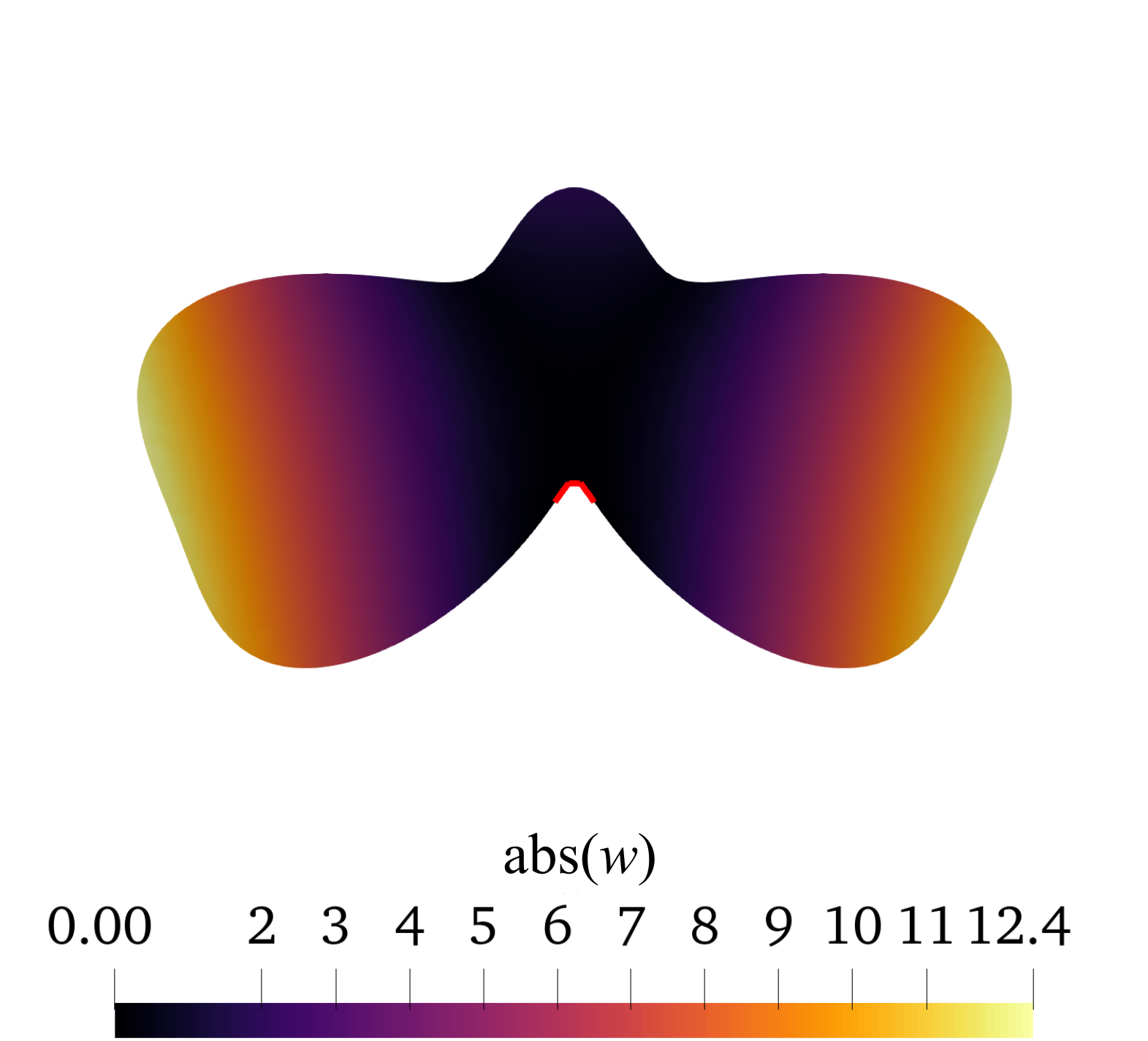}
            };
    \begin{scope}[x={(img.south east)}, y={(img.north west)}]
        \ifarxiv
        \node[
            fill=white,           
            text=black,           
            inner sep=0pt,        
            minimum width=2cm,  
            minimum height=0.1cm, 
            font=\scriptsize       
        ] at (0.42, 0.175) {$\qquad \quad |\w|$}; 
        \else
        \node[
            fill=white,           
            text=black,           
            inner sep=0pt,        
            minimum width=1.5cm,  
            minimum height=0.1cm, 
            font=\scriptsize       
        ] at (0.42, 0.175) {$\qquad \quad |\w|$}; 
        \fi

    \end{scope}
    \end{tikzpicture}
    \caption{$T=4$ s}
    \label{fig:opt n=6, T=4}
\end{subfigure}
\begin{subfigure}{0.32\textwidth}
    \centering
    \begin{tikzpicture}
            \node[anchor=south west, inner sep=0] (img) at (0,0) {
    \includegraphics[width=\linewidth]{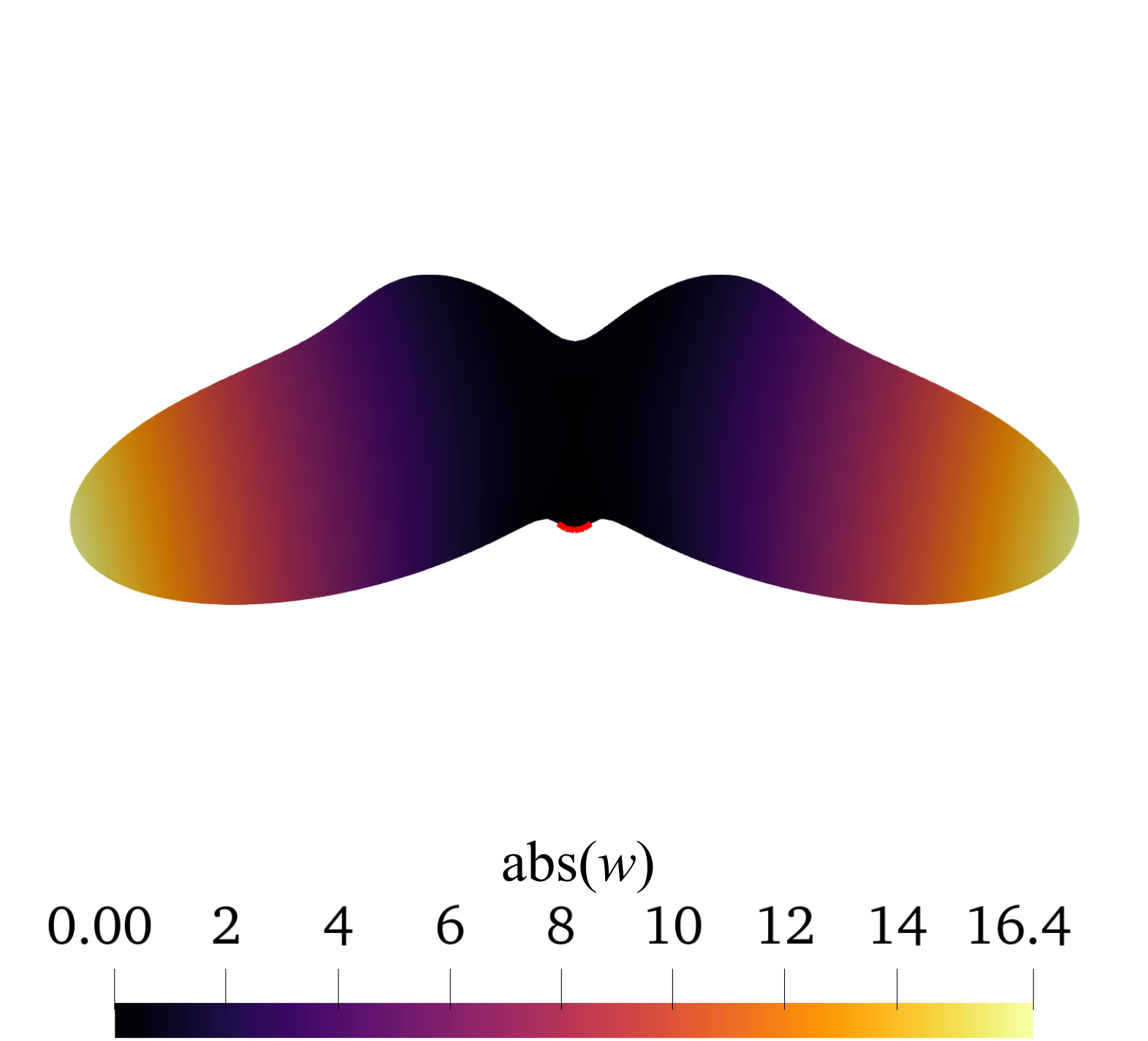}
                };
    \begin{scope}[x={(img.south east)}, y={(img.north west)}]
    \ifarxiv
        \node[
            fill=white,           
            text=black,           
            inner sep=0pt,        
            minimum width=2.0cm,  
            minimum height=0.1cm, 
            font=\scriptsize       
        ] at (0.42, 0.175) {$\qquad \quad |\w|$}; 
    \else
        \node[
            fill=white,           
            text=black,           
            inner sep=0pt,        
            minimum width=1.5cm,  
            minimum height=0.1cm, 
            font=\scriptsize       
        ] at (0.42, 0.175) {$\qquad \quad |\w|$}; 
    \fi

    \end{scope}
    \end{tikzpicture}
    \caption{$T=4.5$ s}
    \label{fig:opt n=6, T=4.5}
\end{subfigure}
\begin{subfigure}{0.32\textwidth}
    \centering
    \begin{tikzpicture}
            \node[anchor=south west, inner sep=0] (img) at (0,0) {
    \includegraphics[width=\linewidth]{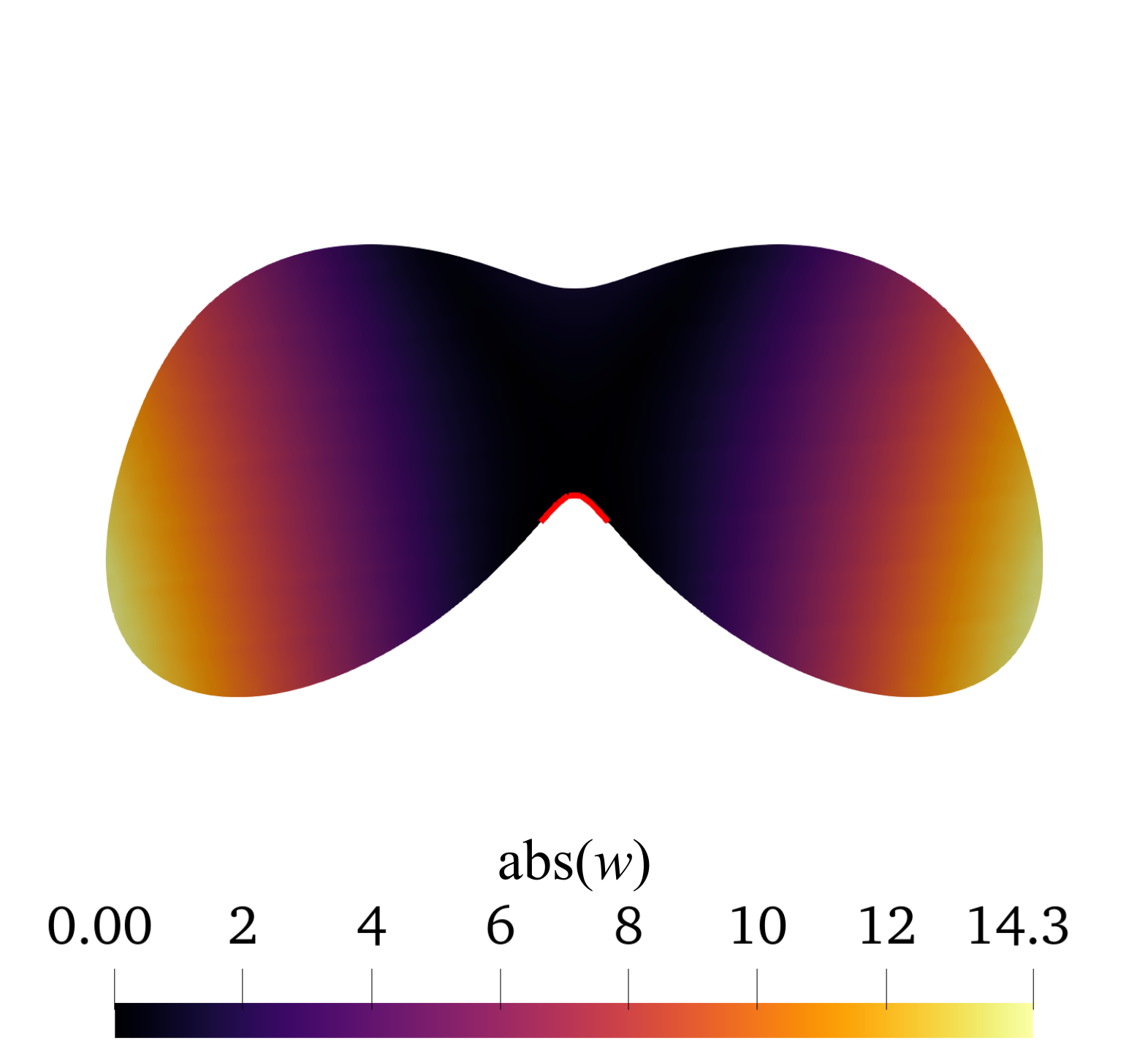}
                };
    \begin{scope}[x={(img.south east)}, y={(img.north west)}]
        \node[
            fill=white,           
            text=black,           
            inner sep=0pt,        
            minimum width=1.5cm,  
            minimum height=0.1cm, 
            font=\scriptsize       
        ] at (0.42, 0.175) {$\qquad \quad |\w|$}; 
    \end{scope}
    \end{tikzpicture}
    \caption{$T=5$ s}
    \label{fig:opt n=6, T=5}
\end{subfigure}
\begin{subfigure}{0.32\textwidth}
    \centering
    \begin{tikzpicture}
            \node[anchor=south west, inner sep=0] (img) at (0,0) {
    \includegraphics[width=\linewidth]{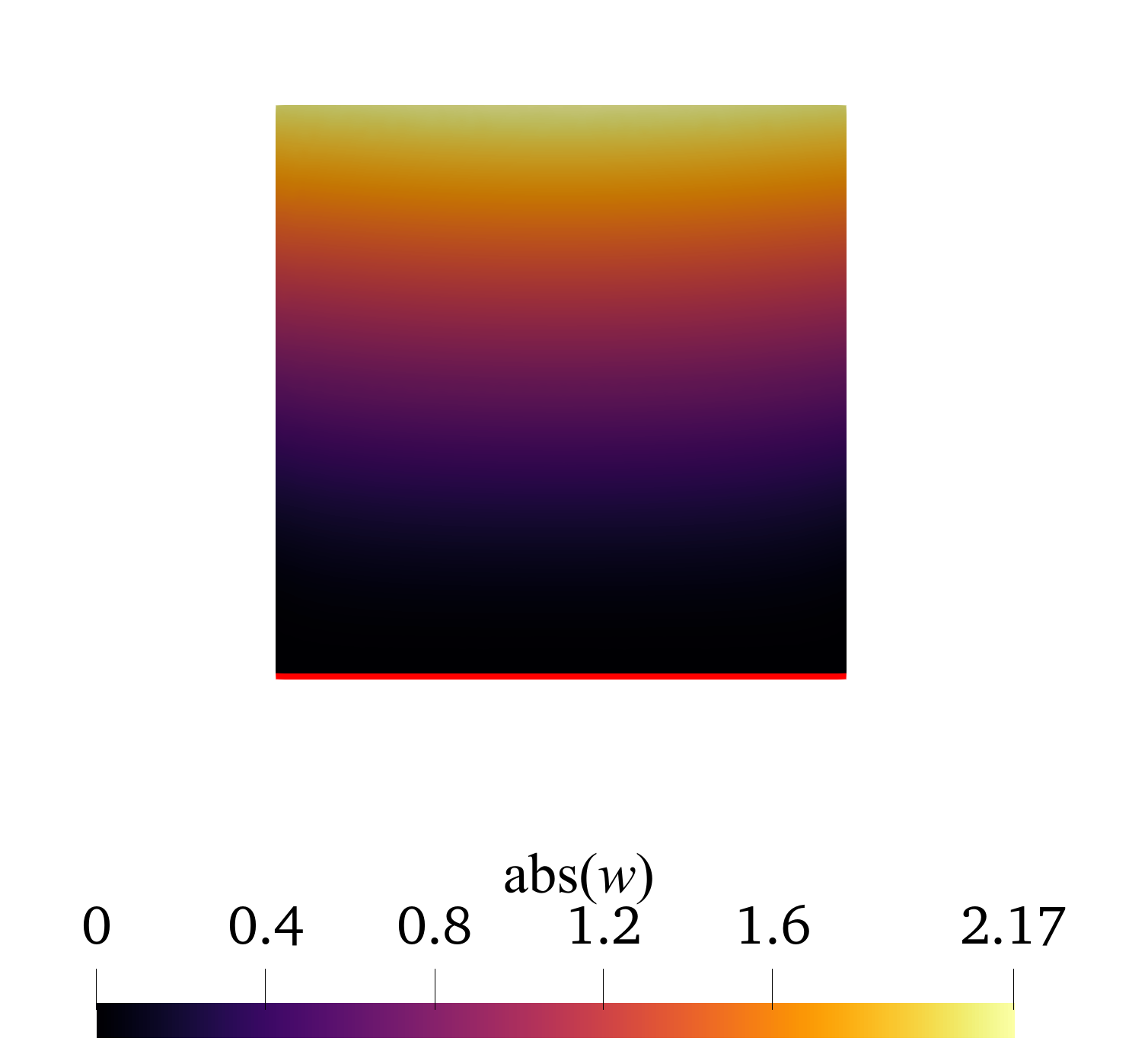}
                };
    \begin{scope}[x={(img.south east)}, y={(img.north west)}]
    \ifarxiv
        \node[
            fill=white,           
            text=black,           
            inner sep=1.5pt,        
            minimum width=2cm,  
            minimum height=0.1cm, 
            font=\scriptsize       
        ] at (0.42, 0.175) {$\qquad \quad |\w|$}; 
    \else
        \node[
            fill=white,           
            text=black,           
            inner sep=1.5pt,        
            minimum width=1.5cm,  
            minimum height=0.1cm, 
            font=\scriptsize       
        ] at (0.42, 0.175) {$\qquad \quad |\w|$}; 
    \fi
    \end{scope}
    \end{tikzpicture}
    \caption{Square}
    \label{fig:reference square, T=5}
\end{subfigure}
\begin{subfigure}{0.66\textwidth}
    \centering
    \includegraphics[width=1\linewidth]{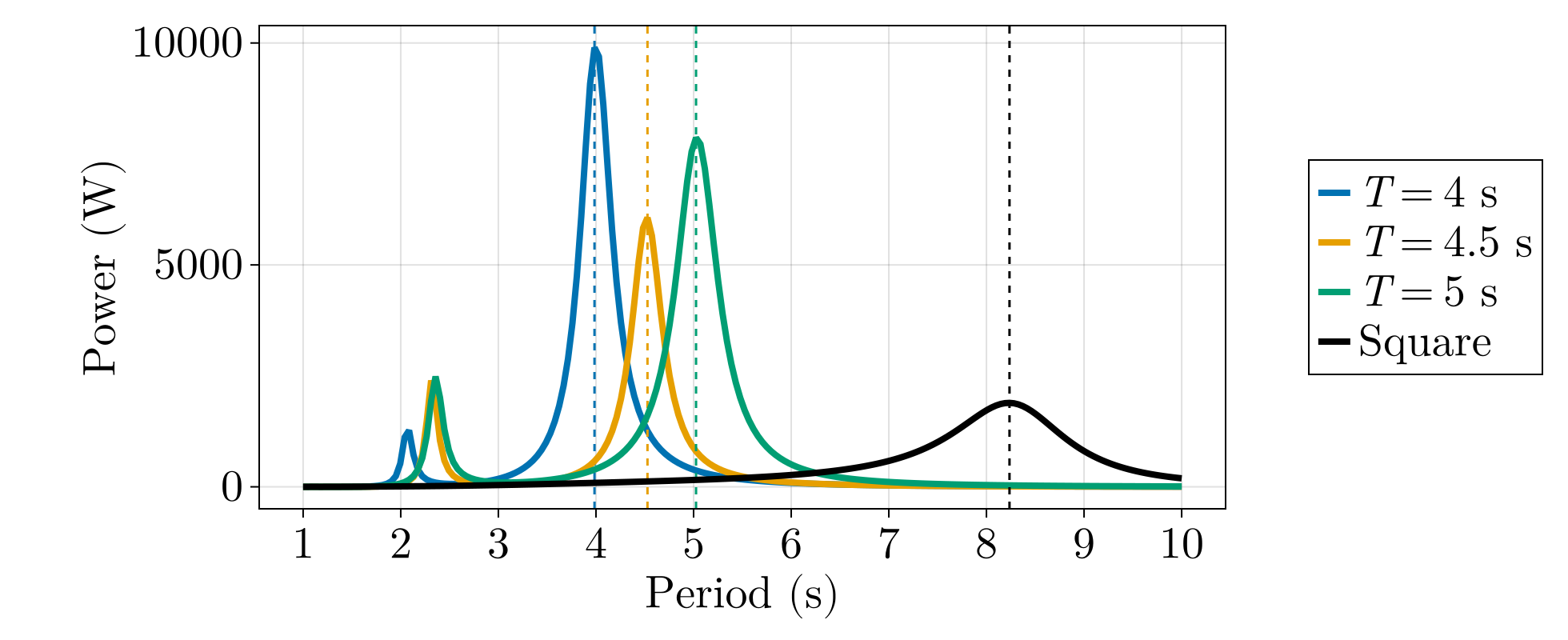}
    \caption{}
    \label{fig:power, T=4,4.5,5}
\end{subfigure}
    \caption{(a)--(c) Shape-optimised PWEC designs. Each design is optimised for a different incident wave period of $T=4$, $4.5$, or $5$ seconds, with $n=6$ series coefficients used to parametrise each design. (d) A square reference PWEC with a side half-length of 0.9385 m and an area equal to that of the PWEC optimised for $T=5$ s. (e) The power generated for each visualised PWEC for a range of wave periods. For (a)--(d), the solid red boundary indicates where the design is clamped while the rest of the boundary is free, and the designs are visualised under a $+90^\circ$ rotation. The plate displacement in (a)--(d) is visualised at the wave period for peak power generation for the given design, as indicated by the dashed vertical lines in (e).}
    \label{fig:shape opt, T=4,4.5,5}
    \captionof{table}{The values of the series coefficients $\boldsymbol{a}$ that generate the PWECs in \autoref{fig:shape opt, T=4,4.5,5}, rounded to four decimal places.}
    \label{tab:shape opt, T=4,4.5,5}
    \begin{tabular}{c|rrrrrr}
     PWEC & $a_0\ \ \ $ & $a_1\ \ \ $ & $a_2\ \ \ $ & $a_3\ \ \ $ & $a_4\ \ \ $ & $a_5\ \ \ $ \\
    \hline
    \autoref{fig:opt n=6, T=4} & --0.2349 & 0.2227 & --0.6814 & 0.3487 & --0.0920 & 0.2066 \\
    \autoref{fig:opt n=6, T=4.5} & --0.4870 & 0.4407 & --0.8302 & 0.0688 & 0.1079 & --0.2246 \\
    \autoref{fig:opt n=6, T=5} & --0.2013 & --0.2282 & --0.7156 & 0.1989 & --0.1714 & 0.0745
    \end{tabular}
\end{figure}

\begin{figure}
    \centering
    \begin{tikzpicture}[overlay]        
    \draw[->, blue, ultra thick] (-0.1, 2.2) node[left] {$\phi^{\rm inc}$} -- (-0.1, 3.2);
    \end{tikzpicture}
\begin{subfigure}{0.32\textwidth}
    \centering
        \begin{tikzpicture}
            \node[anchor=south west, inner sep=0] (img) at (0,0) {
    \includegraphics[width=\linewidth]{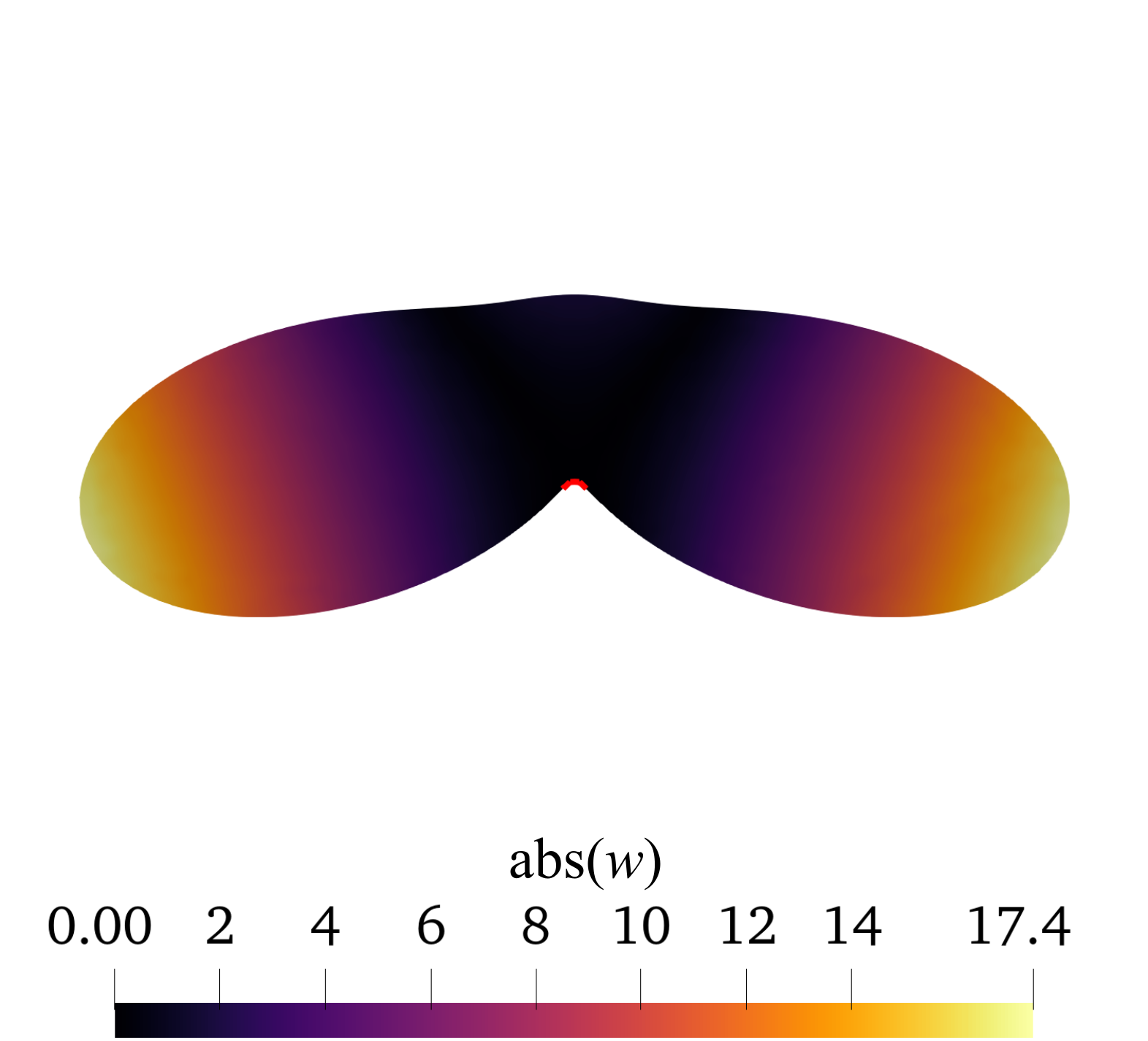}
                };
    \begin{scope}[x={(img.south east)}, y={(img.north west)}]
    \ifarxiv
        \node[
            fill=white,           
            text=black,           
            inner sep=0pt,        
            minimum width=2cm,  
            minimum height=0.1cm, 
            font=\scriptsize       
        ] at (0.42, 0.175) {$\qquad \quad |\w|$}; 
    \else
        \node[
            fill=white,           
            text=black,           
            inner sep=0pt,        
            minimum width=1.5cm,  
            minimum height=0.1cm, 
            font=\scriptsize       
        ] at (0.42, 0.175) {$\qquad \quad |\w|$}; 
    \fi
    \end{scope}
    \end{tikzpicture}
    \caption{$n=4$}
    \label{fig:opt n=4, T=5}
\end{subfigure}
\begin{subfigure}{0.32\textwidth}
    \centering
        \begin{tikzpicture}
            \node[anchor=south west, inner sep=0] (img) at (0,0) {
    \includegraphics[width=\linewidth]{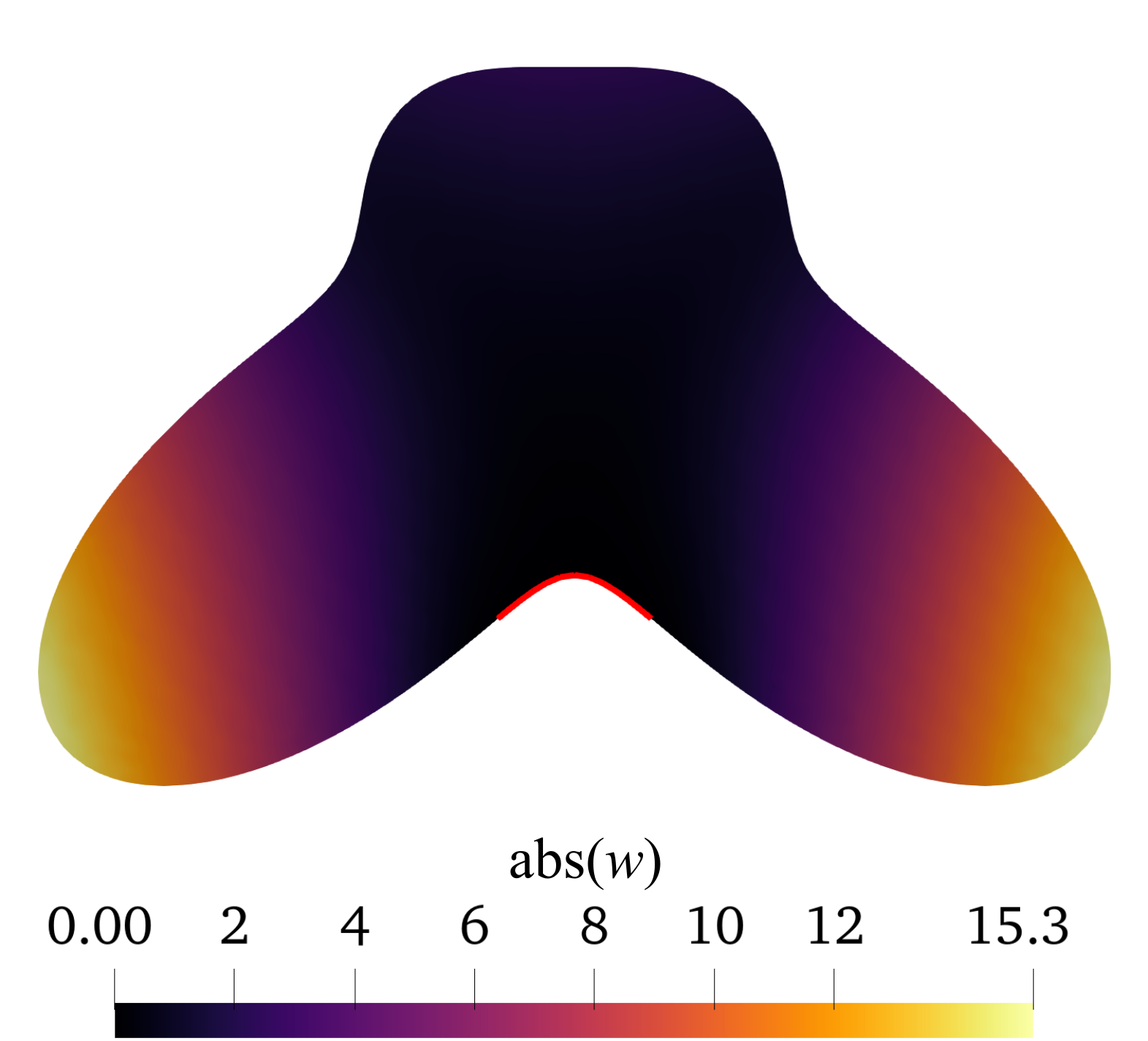}
                    };
    \begin{scope}[x={(img.south east)}, y={(img.north west)}]
    \ifarxiv
        \node[
            fill=white,           
            text=black,           
            inner sep=0pt,        
            minimum width=2cm,  
            minimum height=0.1cm, 
            font=\scriptsize       
        ] at (0.42, 0.175) {$\qquad \quad |\w|$}; 
    \else
        \node[
            fill=white,           
            text=black,           
            inner sep=0pt,        
            minimum width=1.5cm,  
            minimum height=0.1cm, 
            font=\scriptsize       
        ] at (0.42, 0.175) {$\qquad \quad |\w|$}; 
    \fi
    \end{scope}
    \end{tikzpicture}
    \caption{$n=5$}
    \label{fig:opt n=5, T=5}
\end{subfigure}
\begin{subfigure}{0.32\textwidth}
    \centering
        \begin{tikzpicture}
            \node[anchor=south west, inner sep=0] (img) at (0,0) {
    \includegraphics[width=\linewidth]{figures/shape_opt_PZT_n=6_T=5.0.png}
                    };
    \begin{scope}[x={(img.south east)}, y={(img.north west)}]
        \node[
            fill=white,           
            text=black,           
            inner sep=0pt,        
            minimum width=1.5cm,  
            minimum height=0.1cm, 
            font=\scriptsize       
        ] at (0.42, 0.175) {$\qquad \quad |\w|$}; 
    \end{scope}
    \end{tikzpicture}
    \caption{$n=6$}
    \label{fig:opt n=6, T=5 - 2}
\end{subfigure}
\begin{subfigure}{0.75\textwidth}
    \centering
    \includegraphics[width=\linewidth]{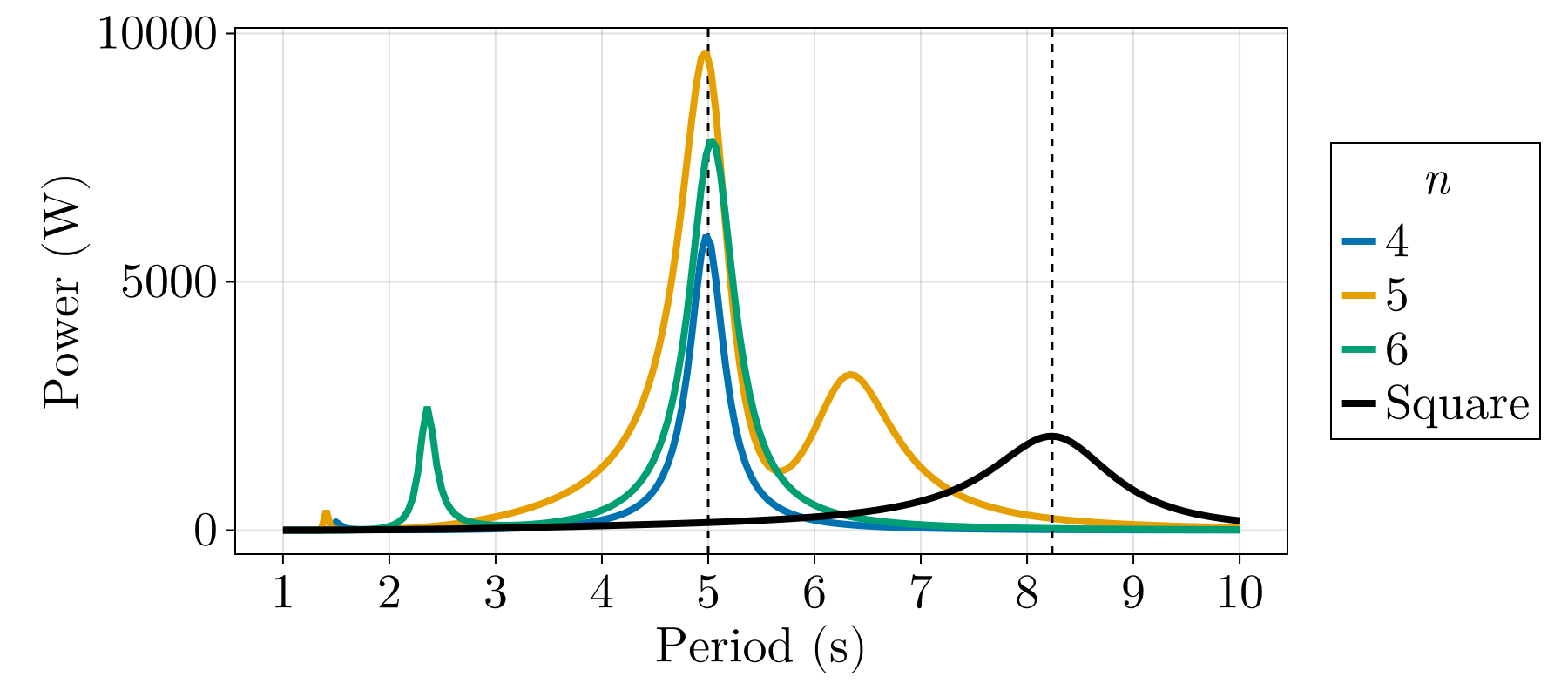}
    \caption{}
    \label{fig:power, n=4,5,6}
\end{subfigure}
    \caption{(a)--(c) Shape-optimised PWEC designs for an incident wave period of $T=5$ s with a varying number of series coefficients $n$ in \autoref{eqn: radius}. (d) The power generation for each design and for the square PWEC from \autoref{fig:shape opt, T=4,4.5,5} for a range of wave periods. In (a)--(c) the red boundaries correspond to fixed boundary conditions and displacements are visualised at the wave period of $T=5$ s.}
    \label{fig:shape opt, n=4,5,6}
    \captionof{table}{The values of the series coefficients $\boldsymbol{a}$ that generate the PWECs in \autoref{fig:shape opt, n=4,5,6}, rounded to four decimal places.}
    \label{tab:shape opt, n=4,5,6}
    \begin{tabular}{c|rrrrrr}
     PWEC & $a_0\ \ \ $ & $a_1\ \ \ $ & $a_2\ \ \ $ & $a_3\ \ \ $ & $a_4\ \ \ $ & $a_5\ \ \ $ \\
    \hline
    \autoref{fig:opt n=4, T=5}   & --0.4853 & 0.3821  & --0.9347  & 0.3329 &   --$\ \ \ $    & --$\ \ \ $ \\
    \autoref{fig:opt n=5, T=5} & 0.1050   & --0.2755 & --0.0744 & 0.3194 & --0.2117 & --$\ \ \ $ \\
    \autoref{fig:opt n=6, T=5}/\ref{fig:opt n=6, T=5 - 2}   & --0.2013 & --0.2282 & --0.7156  & 0.1989 & --0.1714 & 0.0745
    \end{tabular}
\end{figure}

\subsection{Potential for broadband power generation}

\begin{figure}
    \centering
        \begin{tikzpicture}
            \node[anchor=south west, inner sep=0] (img) at (0,0) {
   \includegraphics[width=0.8\textwidth]{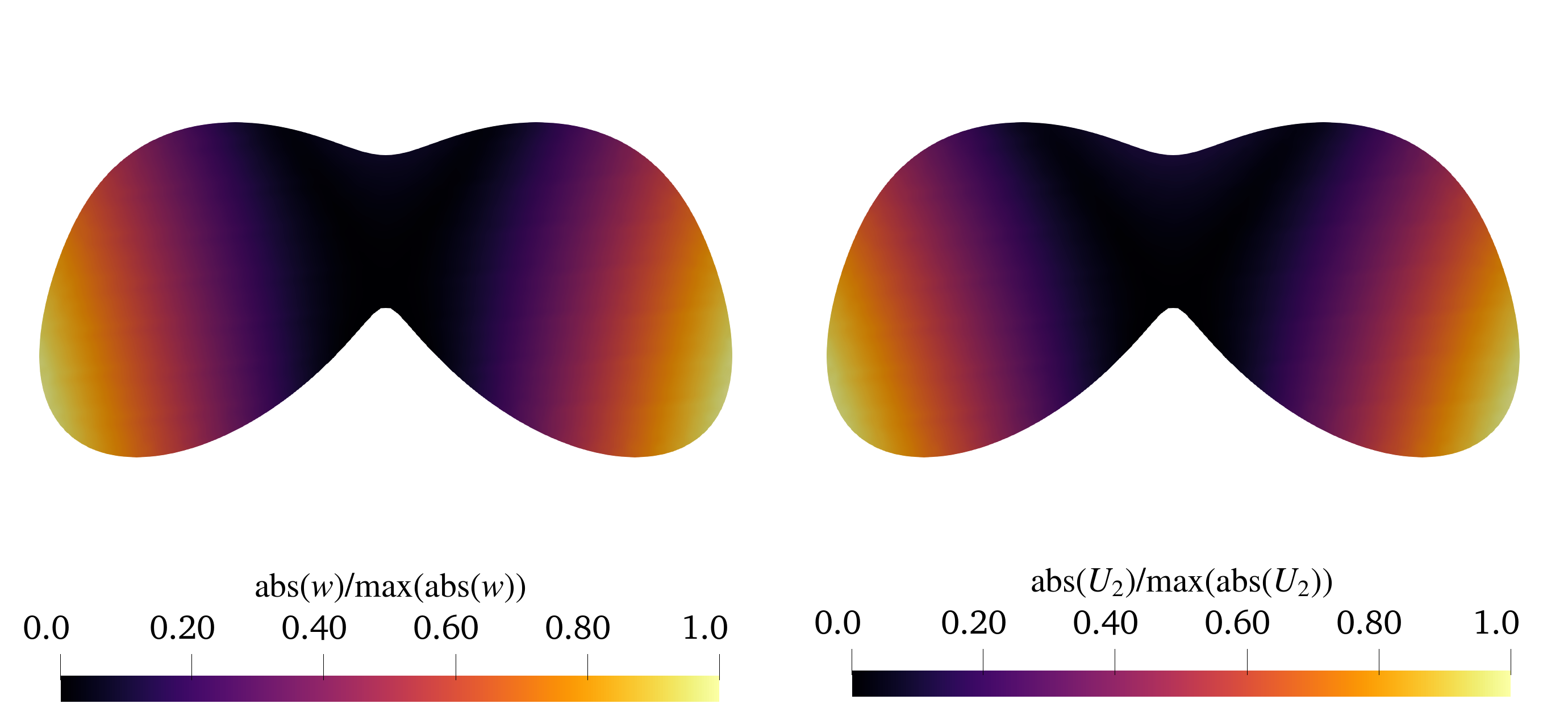}
    };
    \begin{scope}[x={(img.south east)}, y={(img.north west)}]
    \ifarxiv
        \node[
            fill=white,           
            text=black,           
            inner sep=0pt,        
            minimum width=3cm,  
            minimum height=0.25cm, 
            font=\scriptsize       
        ] at (0.22, 0.185) {$\qquad|\w|/\mathrm{max}(|\w|)$}; 

        \node[
            fill=white,           
            text=black,           
            inner sep=0pt,        
            minimum width=4cm,  
            minimum height=0.25cm, 
            font=\scriptsize       
        ] at (0.72, 0.185) {$\qquad|U_2|/\mathrm{max}(|U_2|)$}; 
    \else
        \node[
            fill=white,           
            text=black,           
            inner sep=0pt,        
            minimum width=2.5cm,  
            minimum height=0.1cm, 
            font=\scriptsize       
        ] at (0.22, 0.18) {$\qquad|\w|/\mathrm{max}(|\w|)$}; 

        \node[
            fill=white,           
            text=black,           
            inner sep=0pt,        
            minimum width=3cm,  
            minimum height=0.1cm, 
            font=\scriptsize       
        ] at (0.72, 0.185) {$\qquad|U_2|/\mathrm{max}(|U_2|)$}; 
    \fi
    \end{scope}
    \end{tikzpicture}
    \caption{A comparison between the (left) normalised displacement at a wave period of 5 s and (right) the normalised second eigenmode for the PWEC from \autoref{fig:opt n=6, T=5} that is shape optimised for a wave period $T=5$ s.}
    \label{fig:compare modes}
\end{figure}

While the above results clearly demonstrate how power generation at a single wave period can be improved via shape optimisation of PWECs, broadband power generation would be required for PWECs to be practical.  To this end, we considered shape optimisation of a PWEC to maximise the power generated for multiple incident wave periods (i.e., using the sum of multiple objectives as per \autoref{eqn: power functional}). With this approach the resulting designs tended to maximise power at a particular wave period rather than at multiple desired wave periods. To gain insight into this phenomenon, \autoref{fig:compare modes} compares the normalised displacement and normalised second eigenmode of the PWEC optimised for $T=5$ s in \autoref{fig:opt n=6, T=5}. \autoref{fig:compare modes} shows that the normalised displacement and normalised eigenmode are visually indistinguishable, suggesting that the optimiser is obtaining PWEC designs that have a dry mode of the plate at the same frequency as the specified incident wave the PWEC is optimised for. This is not surprising, because it is well known that at resonance, the power generated by the system increases \cite{renzi2016hydroelectromechanical}. The problem of optimising a single PWEC for power generation across multiple wave periods is therefore challenging, because it requires aligning the device's natural periods with multiple target wave periods. 

An alternative to optimising a single PWEC design for multiple wave periods is to optimise several PWECs simultaneously for different desired incident wave periods. Here, there are two clear options: (i) simultaneous optimisation of several PWECs with a set of optimisation parameters for each individual PWEC; or (ii) separating the optimisation for each incident wave period and combining the PWECs as a post-processing step. The first option is intractable with gradient-free optimisation because solving \autoref{eqn: the model} for multiple structures is more expensive and many more solutions of \autoref{eqn: the model} will be required as the number of design variables increases. On the other hand, the second option is only appropriate when the multiple scattering effects are small. 

\begin{figure}
    \centering
    \begin{subfigure}{\textwidth}
        \centering
        \includegraphics[width=0.75\linewidth]{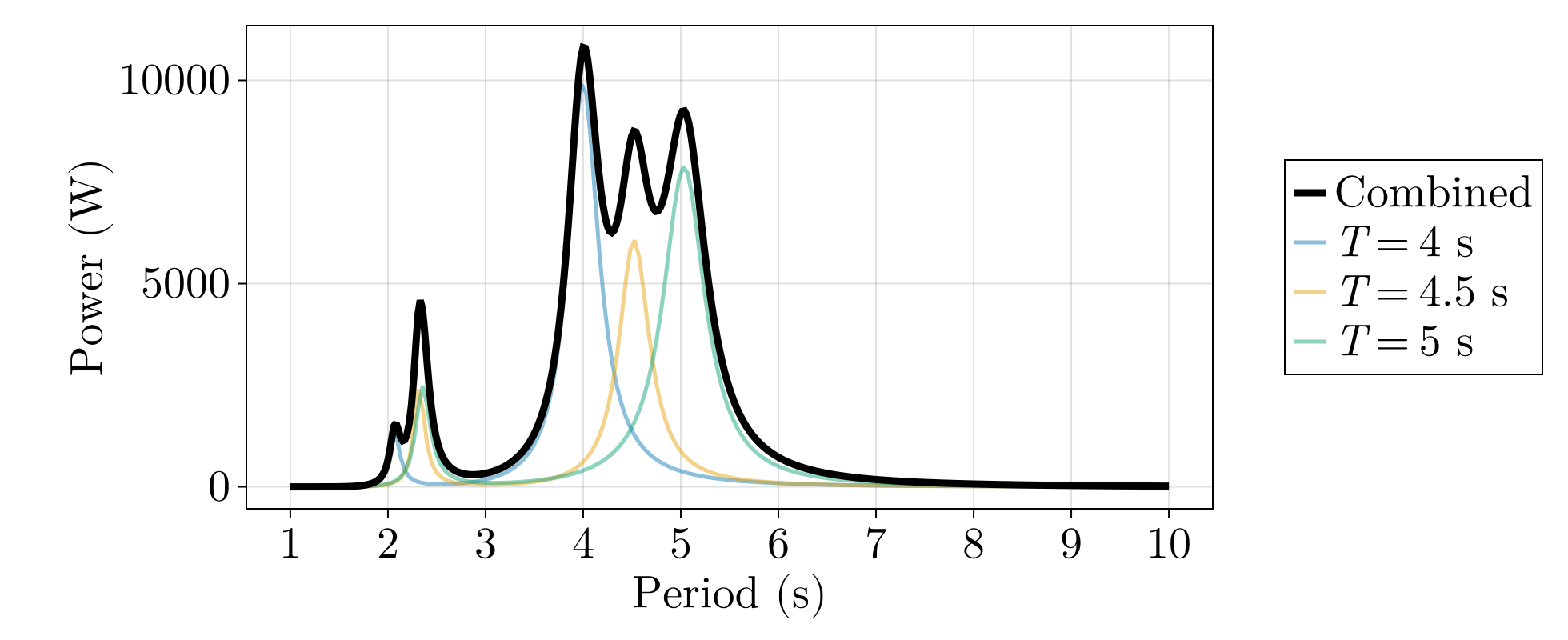}
        \caption{}
    \end{subfigure}
    \begin{subfigure}{\textwidth}
        \centering
                \begin{tikzpicture}
            \node[anchor=south west, inner sep=0] (img) at (0,0) {
        \includegraphics[width=1\linewidth]{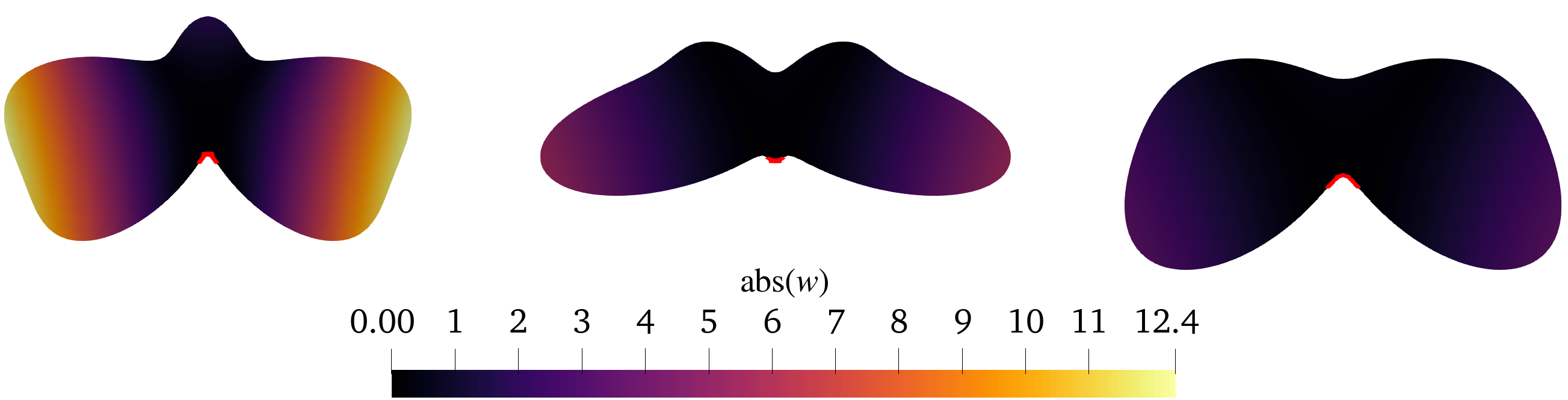}
        };
            \begin{scope}[x={(img.south east)}, y={(img.north west)}]
        \node[
            fill=white,           
            text=black,           
            inner sep=0pt,        
            minimum width=2.5cm,  
            minimum height=0.1cm, 
            font=\small      
        ] at (0.47, 0.29) {$\qquad|\w|$}; 
    \end{scope}
    \end{tikzpicture}
        \caption{$T=4$~s}
    \end{subfigure}
    \begin{subfigure}{\textwidth}
        \centering
                        \begin{tikzpicture}
            \node[anchor=south west, inner sep=0] (img) at (0,0) {
        \includegraphics[width=1\linewidth]{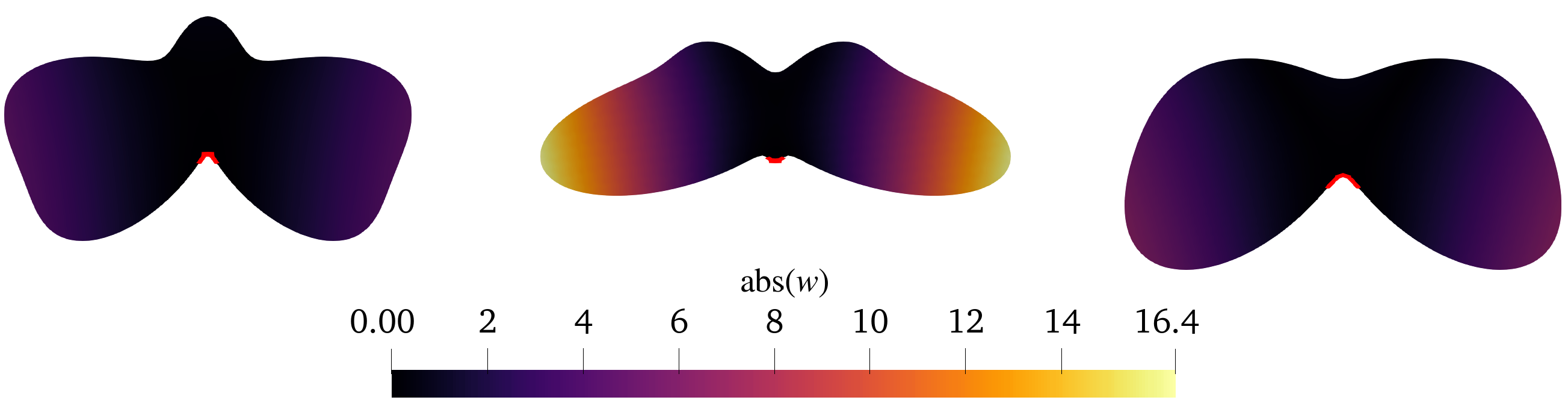}
                };
            \begin{scope}[x={(img.south east)}, y={(img.north west)}]
        \node[
            fill=white,           
            text=black,           
            inner sep=0pt,        
            minimum width=2.5cm,  
            minimum height=0.1cm, 
            font=\small      
        ] at (0.47, 0.29) {$\qquad|\w|$}; 
    \end{scope}
    \end{tikzpicture}
        \caption{$T=4.5$~s}
    \end{subfigure}
    \begin{subfigure}{\textwidth}
        \centering
                        \begin{tikzpicture}
            \node[anchor=south west, inner sep=0] (img) at (0,0) {
        \includegraphics[width=1\linewidth]{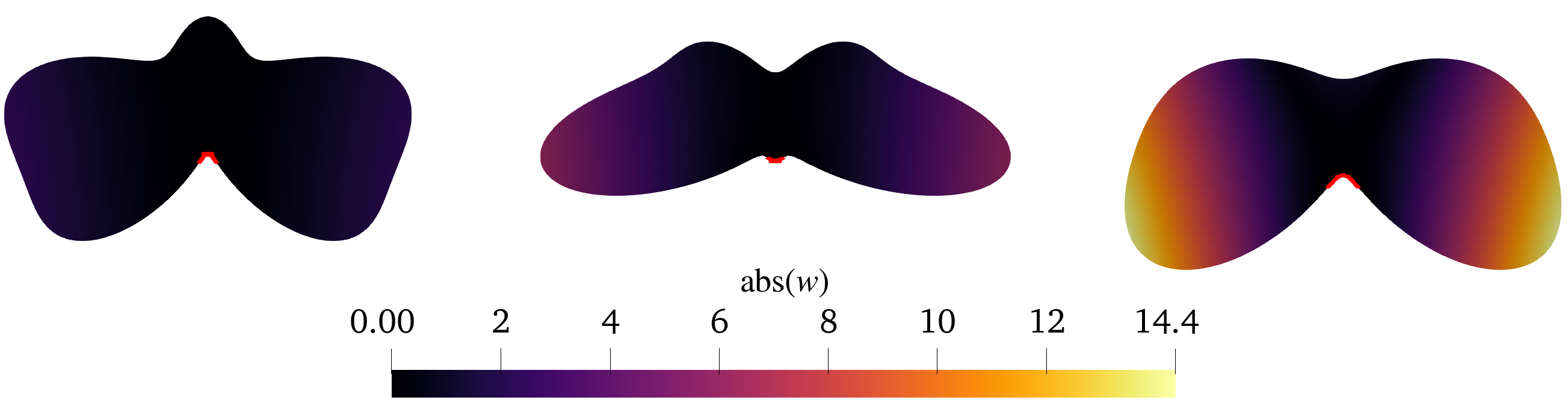}
         };
            \begin{scope}[x={(img.south east)}, y={(img.north west)}]
        \node[
            fill=white,           
            text=black,           
            inner sep=0pt,        
            minimum width=2.5cm,  
            minimum height=0.1cm, 
            font=\small      
        ] at (0.47, 0.29) {$\qquad|\w|$}; 
    \end{scope}
    \end{tikzpicture}
        \caption{$T=5$~s}
    \end{subfigure}
    \ifarxiv
        \begin{tikzpicture}[overlay]        
        \draw[->, blue, ultra thick] (-0.1, 2.7) node[left] {$\phi^{\rm inc}$} -- (-0.1, 2.7+0.5);
        \draw[->, blue, ultra thick] (-0.1, 7.5) node[left] {$\phi^{\rm inc}$} -- (-0.1, 7.5+0.5);
        \draw[->, blue, ultra thick] (-0.1, 12.2) node[left] {$\phi^{\rm inc}$} -- (-0.1, 12.2+0.5);
        \end{tikzpicture}\vspace{-0.5cm}
    \else
        \begin{tikzpicture}[overlay]        
        \draw[->, blue, ultra thick] (-0.1, 2.7) node[left] {$\phi^{\rm inc}$} -- (-0.1, 2.7+0.5);
        \draw[->, blue, ultra thick] (-0.1, 7.1) node[left] {$\phi^{\rm inc}$} -- (-0.1, 7.1+0.5);
        \draw[->, blue, ultra thick] (-0.1, 11.5) node[left] {$\phi^{\rm inc}$} -- (-0.1, 11.5+0.5);
        \end{tikzpicture}\vspace{-0.5cm}
    \fi
    \caption{(a) Computed power generation across a range of wave periods for a configuration of multiple PWECs optimised for different incident wave periods. The shape-optimised PWECs from \autoref{fig:shape opt, T=4,4.5,5} are positioned with centres $4\, \mathrm{m}$ apart along the direction perpendicular to the incident wave.  (b)--(d) Computed displacements of the configuration of three PWECs at the wave periods of $T=4$, $4.5$ and $5 \, \mathrm{s}$, respectively. }
    \label{fig:shape opt combine}
\end{figure}

We explore the second option by configuring the shape-optimised PWECs from \autoref{fig:shape opt, T=4,4.5,5}, translating their centres along a direction that is perpendicular to the incident wave. This choice reduces the effect of scattering on neighbours. \autoref{fig:shape opt combine} shows the power generation and plate displacements for this configuration of the optimised PWECs for several wave periods. We see that high power generation is achieved over a broader range of periods than for each optimised PWEC separately. Furthermore, we can see how at each of the wave periods of 4, 4.5 and 5 s, only the PWEC optimised for that wave period undergoes significant displacement and therefore generates the majority of the power. This suggests that appropriately configured arrays of PWECs optimised for different wave periods could yield significant broadband power generation. We remark that although the concept of combining wave energy devices tuned across a range of frequencies for broadband capture is not new \cite{Jimenez2017,Wilks2022,Westcott_Bennetts_Sergiienko_Cazzolato_2024,Westcott2026}, to our knowledge this is the first example using PWECs.

\section{Conclusion}\label{sec: conclusions}
In this paper we present the three-dimensional hydroelectromechanical modelling of submerged bimorph PWECs, numerical results for different boundary conditions and incident wave angles, and an investigation of shape optimisation of PWECs to improve power generation. The hydroelectromechanical model is derived for a two-dimensional flat plate with a piecewise-smooth boundary consisting of a general elastic substrate material between two oppositely-poled piezoelectric layers. The derivation accommodates non-standard material symmetries and new device geometries and configurations. This generality is important because many piezoelectric materials possess non-standard symmetries and anisotropy (see \cite{YangIntroPZ}) and it enables the modelling of more realistic PWEC design configurations as well as the exploration of PWEC design to obtain increased power generation.

To solve the three-dimensional hydroelectromechanical model we extend and apply our techniques developed separately for wave scattering by submerged and surface-mounted elastic plates \cite{wilks2025waterwavescatteringsurfacemounted,wilks2026_submerged_plate}. We give numerical results for the displacements and power generation of square PWECs with different boundary conditions, including clamped, simply supported, free, and mixed (left-clamped). The results show that clamped and simply supported boundary conditions give the largest power generation. The left-clamped configuration gives slightly lower power generation while likely being more feasible from an ocean engineering point of view. We also consider varying the incident wave angle for the left-clamped PWEC. The results suggest that the effect of varying the incident wave angle is relatively small, at least for a square PWEC with an isotropic elastic substrate and transversely isotropic piezoelectric layers. Future work should investigate the effect of the incident wave angle on power generation for piezoelectric materials that are strongly anisotropic, as well as for different PWEC geometries.

We also present a preliminary investigation of shape optimisation of PWECs, aiming to answer the question: \textit{can shape optimisation yield meaningfully improved PWEC designs?} Using a gradient-free optimisation algorithm, we show that shape optimisation of a PWEC for a specific incident wave period substantially improves power generation compared to a reference design. We find that at the wave period that a PWEC is optimised for, the displacement of the PWEC is approximately proportional to one of the dry modes of vibration. This indicates that the optimiser obtains designs that generate high power at the desired wave period by tuning the PWEC shape to achieve a resonant frequency that coincides with the frequency of the specified incident wave. Optimising a single PWEC for multiple wave periods remains challenging due to the need to align the dry modes with each target wave period. As an alternative approach, we show that a configured array of PWECs, with each PWEC optimised for a different incident wave period, can yield significant power generation over a broader range of wave periods compared to a single optimised PWEC. Overall, our results demonstrate that shape optimisation in the context of PWEC design has significant potential for improving  the efficiency of PWEC devices, particularly when these optimised devices are combined to achieve broadband power absorption.

In the future we plan to develop the necessary computational methods to achieve gradient-based shape and topology optimisation of PWECs using unfitted finite elements based on the techniques proposed by \cite{Wegert_Colomés_Meylan_Thamwattana_Challis_2026} and \cite{Wegert_Manyer_Mallon_Badia_Challis_2025}. In this context topology optimisation could be particularly advantageous because it will allow PWEC designs to naturally split into multiple disjoint domains that can more easily achieve resonance at multiple wave periods. Furthermore, since power generation tends to peak at resonance and could induce large displacements, future work should consider nonlinear analysis.

\vskip6pt

\ack{This research was supported by the Australian Government through the Australian Research Council (ARC), Discovery Grant DP240102104. \newline\textbf{Declaration of use of AI.} OpenAI Codex (GPT-6) was used in December 2026 to assist with a pre-submission audit of the manuscript. This included checks of grammar, spelling, LaTeX, notation, cross-references, bibliography formatting, and the internal consistency of displayed equations. The tool also implemented author-approved editorial and typographical corrections arising from the audit and assisted with compiling and checking the LaTeX source. It was not used to conduct the research or generate the data, numerical results, figures, or scientific conclusions. All suggestions and changes were reviewed by the authors, who take full responsibility for the accuracy and content of the manuscript.}

\vskip2pc

\bibliographystyle{RS}
\bibliography{main}

\end{document}